\documentclass[11pt,a4paper]{article}
\pdfoutput=1
\usepackage[margin=2.3cm]{geometry}
\usepackage[T1]{fontenc}
\usepackage[utf8]{inputenc}
\usepackage{cmap}
\usepackage{textcomp}
\usepackage{amsmath,amssymb}
\usepackage{lmodern}

\usepackage{microtype}
\usepackage{newunicodechar}
\newunicodechar{−}{\ensuremath{-}}
\newunicodechar{µ}{\textmu}
\newunicodechar{μ}{\ensuremath{\mu}}
\newunicodechar{×}{\ensuremath{\times}}
\newunicodechar{Ξ}{\ensuremath{\Xi}}
\newunicodechar{ξ}{\ensuremath{\xi}}
\newunicodechar{Φ}{\ensuremath{\Phi}}
\newunicodechar{σ}{\ensuremath{\sigma}}
\newunicodechar{κ}{\ensuremath{\kappa}}
\newunicodechar{Δ}{\ensuremath{\Delta}}
\newunicodechar{ε}{\ensuremath{\varepsilon}}
\newunicodechar{φ}{\ensuremath{\phi}}
\newunicodechar{τ}{\ensuremath{\tau}}
\newunicodechar{θ}{\ensuremath{\theta}}
\newunicodechar{γ}{\ensuremath{\gamma}}
\newunicodechar{β}{\ensuremath{\beta}}
\newunicodechar{α}{\ensuremath{\alpha}}
\usepackage{longtable,booktabs,array,calc}
\usepackage{needspace}
\usepackage{graphicx,float}
\usepackage[labelformat=empty,font=small,justification=justified,skip=4pt]{caption}
\usepackage[hidelinks,pdftitle={Theory of the triboelectric series and thermoelectric charging in conductors and insulators at a finite contact},pdfauthor={Ji-Ho Mun, Donggeun Kang, Jaeuk Seo, Yong-Hyun Kim}]{hyperref}
\providecommand{\tightlist}{\setlength{\itemsep}{0pt}\setlength{\parskip}{0pt}}

\begin{document}
\begin{center}{\Large\bfseries Theory of the triboelectric series and thermoelectric charging in conductors and insulators at a finite contact}\end{center}
\begin{center}Ji-Ho Mun\textsuperscript{1}, Donggeun Kang\textsuperscript{2}, Jaeuk
Seo\textsuperscript{1}, and Yong-Hyun Kim\textsuperscript{1,*}\end{center}

\begin{center}\emph{\textsuperscript{1}Department of Physics, Korea Advanced Institute
of Science and Technology (KAIST), Daejeon 34141, Republic of Korea}\end{center}

\begin{center}\emph{\textsuperscript{2}Department of Physics and Chemistry, Korea
Military Academy, Seoul 01805, Republic of Korea}\end{center}

\begin{center}\textsuperscript{*}Corresponding author: yong.hyun.kim@kaist.ac.kr\end{center}

\vspace{\baselineskip}\noindent We extend our thermoelectric theory of the triboelectric series,
developed for an infinite contact, to a finite contact such as an
asperity, to heat exchange across the interface, and to insulators.
Frictional heat raises the temperature of each surface and shifts its
electrochemical potential in proportion to the temperature rise and to
the Seebeck coefficient \emph{S}. The Kelvin part of the shift, the
temperature dependence of the chemical potential, changes the work
function of the heated surface and acts across the gap as a
temperature-dependent contact potential, in conductors and insulators
alike. In a conductor the remaining transport part is carried by a
thermoelectric double layer, and the full shift appears between the
interiors, as in a thermocouple. The polarity and the amount of transfer
follow a generalized triboelectric factor, which scales as the
triboelectric factor of our earlier work {[}Phys. Rev.~Res. \textbf{4},
023131 (2022){]} at contacts broader than the thermal penetration depth
and as \(S_{K}/k\) at smaller ones, with \(S_{K}\) the Kelvin part of
\emph{S} and \emph{k} the thermal conductivity. Because the potential
acts across a gap of about 1 nm, a temperature rise of about 15 mK at a
micrometer asperity suffices for the charge of about 3 µC m\textsuperscript{−2} measured
between PTFE and nylon, well within the heat dissipated in ordinary
sliding. The theory also offers clues to cyclic series and to charging
between identical materials, where the body whose surface runs hotter
takes the sign of \emph{S}. The coarse order of the series is set by the
materials and its fine order by the contact, which may be why the series
is hard to reproduce.

\clearpage
\hypertarget{i.-introduction}{%
\subsection{I. INTRODUCTION}\label{i.-introduction}}

Triboelectric charging is among the oldest electrical phenomena and
matters in technologies from xerography to powder handling, yet no
accepted rule predicts from measurable properties which of two materials
charges positive, or how much charge moves {[}1,2{]}. Triboelectric
series have been compiled since the eighteenth century, but they
disagree with one another, which has left the impression that the order
is fundamentally unpredictable {[}3{]}. The best established rule,
electron transfer driven by the difference of work functions, accounts
for charging between metals {[}4{]}, but it contains no reference to
friction and does not explain why identical materials charge or why
rubbing harder adds charge. Recent experiments show that even identical
samples order themselves into a series through their contact history
{[}5{]}. Proposals based on ions {[}6{]}, material transfer {[}7{]}, and
flexoelectricity {[}8,9{]} each address part of the problem.

We have proposed that triboelectric charging is driven by the
interfacial thermoelectric effect {[}10,11{]}, in a model of two
semi-infinite bodies in contact over their whole face, that is, an
infinite contact. Frictional heat raises the surface temperature, and
the Seebeck effect of each body turns the temperature field into an
electrostatic potential and a space charge. In that picture the
triboelectric series is ordered by the triboelectric factor
\(\xi = S/\sqrt{\rho_{m}ck}\), where \emph{S} is the Seebeck coefficient
(thermopower), \(\rho_{m}\) the density, \emph{c} the specific heat, and
\emph{k} the thermal conductivity. This factor ranks the surface
potentials of two bodies receiving the same heat and reproduces most of
an empirical series {[}12{]} from tabulated or computed properties alone
{[}10{]}. In a second step we quantified the transferred charge: the
heat-induced surface charge is
\(\sigma = - \varepsilon SQ_{0}/(2k\tau)\), with ε the permittivity, for
heat \(Q_{0}\) released every interval τ and divided equally between the
two bodies, and half the difference of the two surface charges crosses
the interface {[}11{]}. Neither result contains a fitted parameter.

Several questions, however, were left open. First, each heat-induced
surface charge is one half of a neutral double layer, and its
compensating charge lies below the surface. The earlier derivation of
the transferred charge treated the surface charge as an isolated sheet
{[}13{]}, yet for the laterally uniform contacts assumed there, the
double layers produce no field at the interface. Second, the polarity
was assigned through ξ, which ranks surface potentials, but the
magnitude was computed from surface charges proportional to
\(\varepsilon S/k\). The two indicators were used side by side without a
common derivation. Third, the relation to the contact potential was not
worked out. It was not clear what part of the thermoelectric potential
acts across the gap between two bodies, as a contact potential does, and
what part lies inside each body. Fourth, the earlier treatments divided
the frictional heat equally between the two bodies and set the
interfacial thermal conductance to zero, so that no heat was exchanged
across the interface. This left unexamined the flash temperatures, which
set the potential across the gap, and the heat exchange between the two
surfaces, which can change the order of two materials. Fifth, two
observations resist any ranking by a single property of each material,
whether a work function or ξ. In a cyclic triboelectric series, A
charges positively against B, B against C, and C against A {[}14{]}.
Identical materials, between which such a ranking gives no transfer,
nevertheless charge each other when the bodies differ in size {[}15{]}.

Insulators raise a separate difficulty. Their charging is the
long-standing core of the problem {[}1,2{]}, yet the thermoelectric
picture assumed that the carriers redistribute until no current flows
{[}10{]}. In an insulator the bulk dielectric relaxation time can exceed
\(10^{5}\) s, so this limit is not reached during the contact time, and
the case in which charge cannot flow was not treated. The earlier
estimates reproduced the measured magnitude for PTFE and nylon, but only
with a frictional heat flux of \(5 \times 10^{6}\) W m\textsuperscript{−2} into each body
{[}10,11{]}, which corresponds to a real contact pressure of about 1
GPa, well above the yield pressure of polymers (Sec. V).

Here we show that at a finite contact the potential that drives the
transfer is not the field of the surface charge but the thermoelectric
shift of the surface potential itself. In open circuit a surface heated
by \(\Delta T_{s}\) has its electrochemical potential shifted by
\(eS\Delta T_{s}\) relative to the cold interior, whatever the shape of
the heated region. The shift has two parts. The Kelvin part \(S_{K}\) of
the thermopower {[}16{]} is the temperature dependence of the chemical
potential and changes the work function of the heated surface. In a
conductor the transport part \(S_{tr} = S - S_{K}\) is carried by a
thermoelectric double layer whose compensating charge lies within the
thermal penetration depth \(L = 2\sqrt{\alpha t/\pi}\), where
\(\alpha = k/\rho_{m}c\) is the thermal diffusivity and \emph{t} the
time for which the contact is heated. In insulators the carriers cannot
form this layer during the contact time, and only the Kelvin part
remains. In both, the Kelvin part acts across the gap between the bodies
as a temperature-dependent contact potential, added to the intrinsic
one, and charge crosses until the electrochemical potentials of the two
surfaces align. In a conductor the full shift also appears between the
interiors, where it charges only the small capacitance between the
bodies. For insulators and nondegenerate semiconductors the Kelvin part
is most of \emph{S}.

The contact size enters through the flash temperature, which for a heat
flux Φ saturates at \(\Phi a/k\) at a contact of radius \(a \lesssim L\)
instead of growing as \(\Phi L/k\). Because the flash temperature is
proportional to the heat flux, the transfer is governed by a generalized
triboelectric factor, \(\Xi = \tilde{h}\,aS_{K}/k\), which contains only
material properties and the size and duration of the contact. The
dimensionless size factor \(\tilde{h}\) depends only on the ratio
\(a/L\): it tends to a constant at small contacts and to \(L/a\) at
broad ones, so that Ξ scales as \(S_{K}/k\) in the first limit and as
the factor ξ of Ref. {[}10{]} in the second. The field that the double
layers leave at the contact, which Ref. {[}11{]} took as the drive, adds
only a correction smaller by about three orders of magnitude. The heat
fluxes of ordinary friction can then account for the measured charge.

Heat also crosses the interface, and the interfacial thermal conductance
sets how far the two flash temperatures equalize. In weak thermal
contact each surface keeps its own temperature rise and the order
follows Ξ. As the thermal contact improves, the two temperatures
approach each other and the order tends to that of \emph{S}. Materials
with \emph{S} of one sign can therefore change their order from one pair
to another, which would permit a cyclic series. For identical materials
equal heating transfers no charge, and unequal heating remains as a
possible drive. More generally, the transfer depends on the heat flux,
the size and duration of the contact, and the thermal contact as well as
on the materials. The coarse order of the series is then set by the
materials and its fine order by the contact, which may be why the series
is hard to reproduce. We offer these as mechanisms that the model allows
rather than as a complete account of the experiments, and the same
expressions suggest how they can be tested.

Section II describes the heat delivered at a contact, and Sec. III the
thermoelectric shift of the surface potential in conductors and
insulators. Section IV derives the charge transferred across the gap,
compares it with that driven by the surface electric field, and defines
the generalized triboelectric factor. Section V gives the magnitude of
the transfer. Section VI turns to cyclic series and identical materials.
Section VII discusses the reproducibility of the series, the limitations
of the theory, and its tests.

\hypertarget{ii.-heat-at-a-contact}{%
\subsection{II. HEAT AT A CONTACT}\label{ii.-heat-at-a-contact}}

We first describe how heat reaches the two bodies. The temperature in
each body obeys the heat equation

\[\rho_{m}c\,\partial_{t}T = k\nabla^{2}T + s,\quad\quad(1)\]

with \emph{s} a volumetric heat source. Heat released at the interface
enters each body as a flux Φ through its surface, and heat released
below the surface enters through \emph{s} (Sec. III C). At a contact,
heat reaches the two bodies in two ways {[}Figs. 1(a) and 1(b){]}. It is
generated at the interface by friction, or it is exchanged across the
interface between surfaces at different temperatures. The surfaces
differ in temperature either because the bodies do or because frictional
heat raises them to different flash temperatures. We treat frictional
heat, exchange at a temperature difference, and exchange at unequal
flash temperatures in turn, and then the effect of a finite contact
size. Because the heat equation is linear, the three contributions to
the flux into each body add.

\hypertarget{a.-frictional-heat}{%
\subsubsection{A. Frictional heat}\label{a.-frictional-heat}}

Heat generated by friction at the interface enters both bodies {[}Fig.
1(a){]}, so the flux Φ into each body is positive. How the heat is
divided follows from how it is released. The energy released when a bond
breaks is first shared between the two sides of the bond. As the bond is
stretched and broken, its electrons respond within a femtosecond, and
part of the bond energy appears as electronic excitation. Because the
bonding electrons belong to both partners, this electronic energy should
be deposited on the two sides of the interface rather than absorbed by
one of them, as radiation would be. We take the two shares to be equal,
the postulate introduced in Ref. {[}10{]}. Electron--phonon coupling
converts the electronic energy into lattice vibrations within about a
picosecond, so that each surface acquires a local, flash temperature
{[}17{]}.

\begin{figure}[!htbp]
\centering
\includegraphics[width=\linewidth,keepaspectratio]{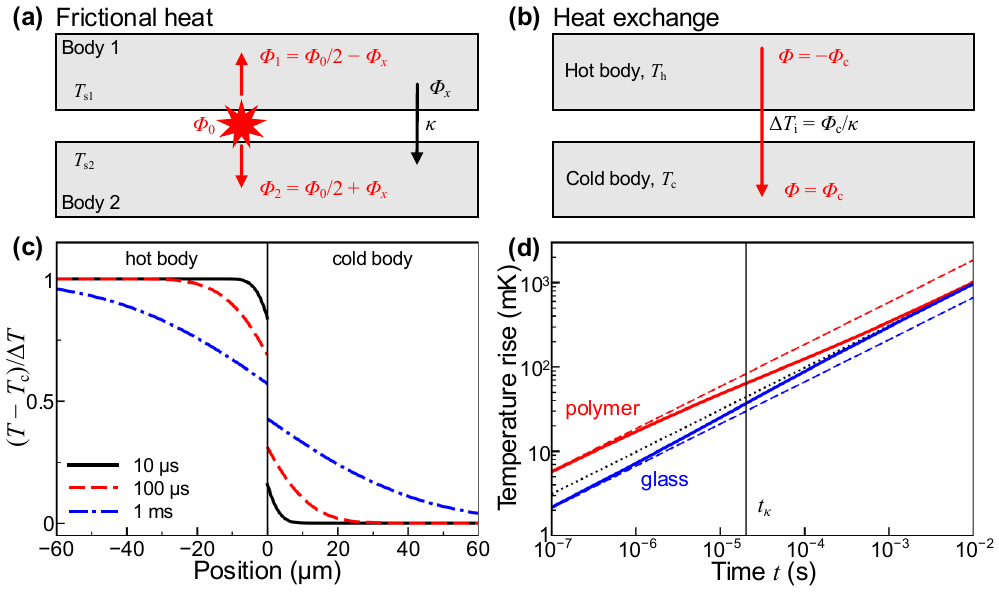}
\caption{\textbf{FIG. 1.} Heat at a contact. (a) Frictional heat
\(\Phi_{0}\) is generated at the interface and divided between the two
bodies. The two surfaces reach flash temperatures \(T_{s1}\) and
\(T_{s2}\) and exchange a flux \(\Phi_{x}\) through the interfacial
thermal conductance κ. (b) Bodies at different temperatures exchange a
flux \(\Phi_{c}\), which leaves the hot body and enters the cold one
across an interfacial step \(\Delta T_{i} = \Phi_{c}/\kappa\). (c)
Temperature profiles across the interface of two quartz bodies brought
into contact at a temperature difference Δ\emph{T}, with
\(\kappa = 10^{5}\) W m\textsuperscript{−2} K\textsuperscript{−1} (\(t_{\kappa} = 70\) µs). (d) Surface
temperature rise of a polymer (effusivity \(b = 612\) W
s\textsuperscript{1/2} m\textsuperscript{−2} K\textsuperscript{−1}) and a glass (\(b = 1700\) W
s\textsuperscript{1/2} m\textsuperscript{−2} K\textsuperscript{−1}) for a constant frictional flux
\(\Phi_{0} = 2 \times 10^{4}\) W m\textsuperscript{−2} generated at the interface, with
\(\kappa = 10^{5}\) W m\textsuperscript{−2} K\textsuperscript{−1}, the upper end of the weak-coupling range
considered in Ref. {[}10{]} (\(t_{\kappa} = 20\) µs). Dashed lines show
equal division without exchange, and the dotted line shows perfect
contact. After \(t_{\kappa}\) the exchange draws the two flash
temperatures together, but a step remains.}
\end{figure}

Two situations differ in how the heat is delivered. In steady sliding,
friction dissipates heat continuously, and the flux is set by the
friction force times the sliding speed over the real contact area (Sec.
V). In contact--separation and collisions, the heat is released during
the contact, over about a microsecond for a collision between grains.
For a flux Φ that enters a broad contact at a constant rate for a time
\emph{t}, the flash temperature of the surface rises above the
temperature of the body by an amount \(\Delta T_{s}\) {[}18{]},

\[\Delta T_{s} = \frac{c_{t}\Phi}{b},\quad\quad c_{t} = 2\sqrt{\frac{t}{\pi}},\quad\quad b = \sqrt{\rho_{m}ck},\quad\quad(2)\]

where \emph{b} is the thermal effusivity. For a given heat per unit
area, \(\Phi t\), the rise scales as \(t^{- 1/2}\), so the time over
which the heat is released matters as much as the heat itself. For the
same flux the material of lower effusivity runs hotter, which is the
origin of the factor ξ of Ref. {[}10{]}. Section II D extends Eq. (2) to
a contact of finite size.

\hypertarget{b.-heat-exchange-at-a-temperature-difference}{%
\subsubsection{B. Heat exchange at a temperature
difference}\label{b.-heat-exchange-at-a-temperature-difference}}

Bodies that touch at different temperatures exchange heat across the
interface {[}Fig. 1(b){]} at a rate limited by the interfacial thermal
conductance κ {[}19{]}. Two half-spaces, initially at \(T_{h}\) and
\(T_{c}\) with \(\Delta T = T_{h} - T_{c}\), touch at \(t = 0\). The two
surfaces do not jump to a common temperature: a step
\(\Delta T_{i} = \Phi_{c}/\kappa\) remains across the interface. Solving
the coupled problem by Laplace transform {[}18{]} gives

\[\Phi_{c}(t) = \kappa\,\Delta T\, e^{\lambda^{2}t}\, \operatorname{erfc}\!\left( \lambda\sqrt{t} \right),\quad\quad\lambda = \kappa\left( \frac{1}{b_{h}} + \frac{1}{b_{c}} \right).\quad\quad(3)\]

At early times, \(t \ll t_{\kappa} = 1/\lambda^{2}\), the flux is
limited by the interface, \(\Phi_{c} \approx \kappa\,\Delta T\), and the
step is nearly the full Δ\emph{T}. At late times the step decays as
\(t^{- 1/2}\) but never vanishes, and the flux approaches the result for
perfect contact,

\[\Phi_{c} \simeq \frac{\Delta T}{\sqrt{\pi t}\,\left( 1/b_{h} + 1/b_{c} \right)}\quad\quad\left( t \gg t_{\kappa} \right).\quad\quad(4)\]

Figure 1(c) shows the temperature profiles for two quartz bodies
(\(b = 1.7 \times 10^{3}\) W s\textsuperscript{1/2} m\textsuperscript{−2} K\textsuperscript{−1}) with
\(\kappa = 10^{5}\) W m\textsuperscript{−2} K\textsuperscript{−1}, for which \(t_{\kappa} \approx 70\) µs.
The step falls from 68\% of Δ\emph{T} at 10 µs to 14\% at 1 ms. For
\(10^{6}\) W m\textsuperscript{−2} K\textsuperscript{−1}, \(t_{\kappa}\) is 0.7 µs. At \(t = 1\) µs these
two conductances give 19\% and 81\% of the perfect-contact flux, with
interfacial steps of 88\% and 38\% of Δ\emph{T}. For
\(\kappa \geq 10^{7}\) W m\textsuperscript{−2} K\textsuperscript{−1} the contact is effectively perfect.

\hypertarget{c.-exchange-at-unequal-flash-temperatures}{%
\subsubsection{C. Exchange at unequal flash
temperatures}\label{c.-exchange-at-unequal-flash-temperatures}}

Equally divided frictional heat (Sec. II A) raises the two surfaces to
different flash temperatures {[}20--22{]}, and heat is exchanged across
the interface through the interfacial thermal conductance κ. The
division is set within a picosecond, whereas the exchange proceeds on
the time \(t_{\kappa} = 1/\lambda^{2}\) of Eq. (3), from a few
nanoseconds for \(\kappa = 10^{7}\) W m\textsuperscript{−2} K\textsuperscript{−1} to milliseconds for
\(10^{4}\) W m\textsuperscript{−2} K\textsuperscript{−1}. This separation allows the division to be treated
as an initial condition and the exchange as a slower process. Let the
frictional flux \(\Phi_{0}\) be generated at the interface and an
exchange flux \(\Phi_{x}\) pass from body 1 to body 2 {[}Fig. 1(a){]},
so that \(\Phi_{1} = \Phi_{0}/2 - \Phi_{x}\) and
\(\Phi_{2} = \Phi_{0}/2 + \Phi_{x}\). With the fluxes taken as constant
over the heating time \emph{t}, the surface temperature of each body
rises by \(c_{t}\Phi_{i}/b_{i}\) {[}Eq. (2){]}. The exchange is driven
by the difference of the two surface temperatures,

\[\Phi_{x} = \kappa\, c_{t}\left( \frac{\Phi_{1}}{b_{1}} - \frac{\Phi_{2}}{b_{2}} \right),\quad\quad(5)\]

which gives

\[\Phi_{x} = \frac{\Phi_{0}}{2}\,\frac{\kappa c_{t}\,\left( 1/b_{1} - 1/b_{2} \right)}{1 + B},\quad\quad B = \kappa c_{t}\left( \frac{1}{b_{1}} + \frac{1}{b_{2}} \right).\quad\quad(6)\]

\emph{B} compares the thermal resistance of the heated layers of the two
bodies, \(c_{t}/b_{i}\) each, with the resistance \(1/\kappa\) of the
interface. The exchange reduces the difference between the two flash
temperatures by the factor \(1/(1 + B)\). For \(B \lesssim 1\) the
interface is the bottleneck, and the two surfaces keep distinct flash
temperatures, which we call weak thermal contact. For \(B \gg 1\) the
bodies are the bottleneck, and the two surfaces approach a common
temperature, which we call intimate contact. Because \(c_{t}\) grows as
\(\sqrt{t}\), \emph{B} grows with the heating time, and a broad contact
held long enough always becomes intimate. For
\(\kappa \rightarrow \infty\) the heat divides in the ratio of the
effusivities, \(\Phi_{1} = \Phi_{0}b_{1}/\left( b_{1} + b_{2} \right)\).
Figure 1(d) shows the surface temperatures of a polymer and a glass that
share a constant frictional flux. The polymer, of lower effusivity, runs
hotter. After \(t_{\kappa} = 20\) µs the exchange draws the two
temperatures together, but because κ is finite they never fully
equalize.

Frictional heating at a contact lasts microseconds to milliseconds (Sec.
II D). For two materials of similar effusivity \emph{b},
\(B \approx 4\kappa\sqrt{t/\pi}/b\). With \(b = 10^{3}\) W
s\textsuperscript{1/2} m\textsuperscript{−2} K\textsuperscript{−1}, \emph{B} is 0.7 for \(\kappa = 10^{4}\)
W m\textsuperscript{−2} K\textsuperscript{−1} and \(t = 1\) ms, 0.7 for \(\kappa = 10^{5}\) W m\textsuperscript{−2} K\textsuperscript{−1} and 10
µs, 7 for \(10^{5}\) W m\textsuperscript{−2} K\textsuperscript{−1} and 1 ms, and 70 for \(10^{6}\) W m\textsuperscript{−2} K\textsuperscript{−1}
and 1 ms. These values hold for a contact broader than the thermal
penetration depth. A smaller contact limits \emph{B} (Sec. II D). For
one material \(1/b_{1} = 1/b_{2}\), and the exchange of Eq. (6)
vanishes. Between bodies of identical material but different size a
residual exchange remains, because their surface temperatures differ.
Equation (5) treats it in the same way (Sec. VI B).

\hypertarget{d.-flash-temperature-at-a-finite-contact}{%
\subsubsection{D. Flash temperature at a finite
contact}\label{d.-flash-temperature-at-a-finite-contact}}

The rise of Eq. (2) assumes one-dimensional heat flow, as for a broad
contact. At a contact of radius \emph{a}, heat also spreads sideways.
For a uniform flux Φ into a disk on an otherwise insulated half-space,
the surface temperature averaged over the disk after a heating time
\emph{t} is {[}18{]}

\[\overline{\Delta T}_{s} = \tilde{h}\,\frac{\Phi a}{k},\quad\quad\tilde{h}\!\left( \frac{a}{L} \right) = \int_{0}^{\infty}\frac{2J_{1}^{2}(u)}{u^{2}}\, \operatorname{erf}\!\left( \frac{\sqrt{\pi}Lu}{2a} \right)du,\quad\quad L = 2\sqrt{\frac{\alpha t}{\pi}},\quad\quad(7)\]

with \(J_{1}\) the Bessel function of order one and
\(\alpha = k/\rho_{m}c\). The size factor \(\tilde{h}\) is the flash
temperature in units of \(\Phi a/k\). Equivalently,
\(\overline{\Delta T}_{s} = \Phi\ell/k\) with \(\ell = a\tilde{h}\), the
depth over which the temperature falls from that of the surface to that
of the body. This depth is \emph{L} at a broad contact and about
\emph{a} at a small one, so the heat is conducted away over the shorter
of the two lengths. For a broad contact, \(a \gg L\),
\(\tilde{h} \rightarrow L/a\) and
\(\overline{\Delta T}_{s} = \Phi L/k\), the one-dimensional result that
grows as \(\sqrt{t}\). It equals the rise \(c_{t}\Phi/b\) of Eq. (2).
For a small contact, \(a \ll L\), the heat spreads in three dimensions,
\(\tilde{h} \rightarrow 8/3\pi\), and the flash temperature saturates at
about \(\Phi a/k\), as for a stationary hot spot {[}18,20--22{]}. In one
dimension the heated layer thickens as \(\sqrt{\alpha t}\) while the
area through which the heat leaves stays fixed, so the surface
temperature keeps rising. From a small contact the heat spreads into a
hemisphere whose surface grows as the square of its radius, and once the
hemisphere is much larger than the contact, after a time of order
\(a^{2}/\alpha\), the heat leaving balances the heat entering and the
surface temperature becomes steady. Figure 2(a) shows Eq. (7) for
contacts of several radii on a polymer. Each curve follows the
one-dimensional \(\sqrt{t}\) rise until \emph{L} reaches \emph{a} and
then saturates near \(\Phi a/k\). Figure 2(b) shows the size factor
\(\tilde{h}\) between its two limits, with the crossover near \(a = L\).
Here \emph{t} is the time for which a contact is heated. In sliding it
is the time an asperity takes to pass a point, \(a/v\), about 1 µs--10
ms for \emph{v} between 10 cm s\textsuperscript{−1} and 1 mm s\textsuperscript{−1} and \(a = 0.1\)--10 µm.
For polymers (\(\alpha \approx 10^{- 7}\) m\textsuperscript{2} s\textsuperscript{−1}), \(L \approx 0.4\) µm
at 1 µs and 11 µm at 1 ms, so an asperity of radius 1 µm is nearly a
broad contact at 1 µs and a small one at 1 ms.

The exchange of Sec. II C carries over to a finite contact when
\(c_{t}/b_{i}\) is replaced by the rise per unit flux of Eq. (7), so
that
\(B = {\tilde{h}}_{1}\kappa a/k_{1} + {\tilde{h}}_{2}\kappa a/k_{2}\),
with \({\tilde{h}}_{i} = \tilde{h}(a/L_{i})\). At a small contact
\emph{B} therefore stops growing and stays at about
\(\kappa a\,(1/k_{1} + 1/k_{2})\). For two polymers (\(k = 0.25\) W m\textsuperscript{−1}
K\textsuperscript{−1}) and \(a = 1\) µm it is about 0.7 for \(\kappa = 10^{5}\) W m\textsuperscript{−2} K\textsuperscript{−1},
so the exchange at an asperity is set by \(\kappa a/k\), however long
the contact lasts.

\begin{figure}[!htbp]
\centering
\includegraphics[width=\linewidth,keepaspectratio]{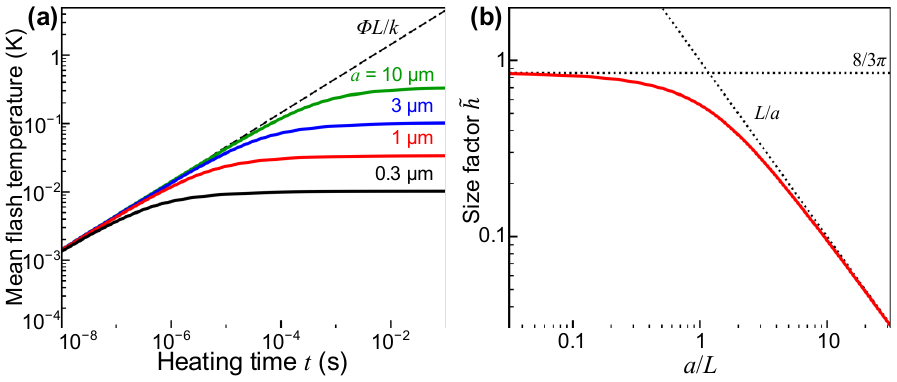}
\caption{\textbf{FIG. 2.} Flash temperature at a finite contact. (a)
Mean surface temperature of a disk of radius \emph{a} on a polymer
(\(k = 0.25\) W m\textsuperscript{−1} K\textsuperscript{−1}, \(\alpha = 10^{- 7}\) m\textsuperscript{2} s\textsuperscript{−1}) heated by
\(\Phi = 10^{4}\) W m\textsuperscript{−2}, Eq. (7), with the one-dimensional rise
\(\Phi L/k\) (dashed). Each curve follows \(\sqrt{t}\) until \(L\)
reaches \emph{a} and then saturates near \(\Phi a/k\). (b) The size
factor \(\tilde{h}\) of Eq. (7) as a function of \(a/L\), with its
limits \(8/3\pi\) and \(L/a\) (dotted).}
\end{figure}

\hypertarget{iii.-thermoelectric-potential-shift-in-conductors-and-insulators}{%
\subsection{III. THERMOELECTRIC POTENTIAL SHIFT IN CONDUCTORS AND
INSULATORS}\label{iii.-thermoelectric-potential-shift-in-conductors-and-insulators}}

We now ask how the temperature rise of Sec. II shifts the potential of a
surface. We derive the shift for a conductor, show that a double layer
carries it at uniform and at finite contacts, and then turn to
insulators.

\hypertarget{a.-potential-shift-and-charge-redistribution}{%
\subsubsection{A. Potential shift and charge
redistribution}\label{a.-potential-shift-and-charge-redistribution}}

In a conductor under open-circuit conditions, once the carriers have had
time to respond, the current density vanishes {[}23{]},
\(\mathbf{J} = \sigma_{e}(\boldsymbol{\mathcal{E}} - S\nabla T) = 0\),
with \(\sigma_{e}\) the electrical conductivity, so that

\[\boldsymbol{\mathcal{E}} = S\nabla T.\quad\quad(8)\]

Here \(\boldsymbol{\mathcal{E}} = \mathbf{E} + \nabla\mu/e\) is the
effective field {[}23{]}, the electrostatic field \textbf{E} together
with the gradient of the chemical potential μ, with \emph{e} the
elementary charge. In terms of the electrochemical potential
\(\widetilde{\mu} = \mu - e\phi\), with φ the electrostatic potential,
\(\mathbf{E} = - \nabla\phi\), Eq. (8) reads

\[\nabla\widetilde{\mu} = eS\nabla T,\quad\quad(9)\]

so the electrochemical potential of a surface whose temperature exceeds
that of the cold interior by \(\Delta T_{s}\) is shifted by
\(eS\Delta T_{s}\) relative to it, whatever the shape of the heated
region. How the shift divides between μ and φ follows from charge
neutrality. Over distances longer than the screening length the carrier
density stays fixed, so the chemical potential follows the temperature
as \(\nabla\mu = eS_{K}\nabla T\), where \(S_{K}\) is the Kelvin part of
the thermopower (Sec. IV B). The electrostatic field is the remainder,
\(\mathbf{E} = S_{tr}\nabla T\), with \(S_{tr} = S - S_{K}\) the
transport part. For uniform \(S_{tr}\) this integrates to
\(\phi = - S_{tr}T + \text{const}\), so a heated surface is at
\(- S_{tr}\Delta T_{s}\) relative to the interior, while its chemical
potential is raised by \(eS_{K}\Delta T_{s}\). How the two parts act on
a second body is the subject of Sec. IV.

A space charge sustains the electrostatic field. Gauss's law gives its
density,

\[\rho_{th} = \nabla \cdot (\varepsilon S_{tr}\nabla T) = \varepsilon S_{tr}\,\nabla^{2}T\quad\quad(10)\]

for uniform ε and \(S_{tr}\). The heat equation, Eq. (1), removes the
need to differentiate \emph{T} twice:

\[\rho_{th} = \varepsilon S_{tr}\left\lbrack \frac{1}{\alpha}\frac{\partial T}{\partial t} - \frac{s}{k} \right\rbrack.\quad\quad(11)\]

The first term gives charge of the sign of \(S_{tr}\) wherever the
temperature is rising, and the second gives charge of the opposite sign
where heat is injected. Inside the source the second term dominates,
because heat flows out and \(\nabla^{2}T < 0\), so the net charge there
is opposite in sign to \(S_{tr}\). Outside the source, where heat
arrives by conduction, the charge has the sign of \(S_{tr}\). At a
surface through which a heat flux Φ enters, the electrostatic field ends
on a sheet of surface charge of density σ. With Fourier's law,
\(k\,\partial T/\partial n = \Phi\) with \emph{n} the outward normal,
Gauss's law gives

\[\sigma = - \frac{\varepsilon S_{tr}\,\Phi}{k},\quad\quad\oint\sigma\, dA = - \frac{\varepsilon S_{tr}P}{k},\quad\quad(12)\]

where the field outside the surface vanishes, as at a laterally uniform
contact, with \emph{P} the total power entering the body. At a finite
contact a fringing field outside alters the local density, but the
integral still holds. For a laterally uniform contact this is the
surface charge of Ref. {[}11{]}, with \(S_{tr}\) in place of \emph{S}.

A temperature gradient acts on the carriers as a thermoelectric force,
and the carriers move until the electrostatic field of their own
redistribution, together with the gradient of their chemical potential,
balances it, which is Eq. (8). The drive does not depend on what the
carriers are. Their kind and density enter only through \emph{S} and its
two parts. Bound charge responds at once and is included in ε. The space
charge of Eq. (10), in contrast, requires free carriers to move over the
depth that the heat reaches, which takes the dielectric relaxation time
\(\tau_{d} = \varepsilon/\sigma_{e}\) {[}24{]}. In metals \(\tau_{d}\)
is below a femtosecond and in doped semiconductors picoseconds or
shorter, so the carriers follow the temperature field at every instant.
In insulators \(\tau_{d}\) is long, and the shift is carried differently
(Sec. III D).

\hypertarget{b.-thermoelectric-double-layer}{%
\subsubsection{B. Thermoelectric double
layer}\label{b.-thermoelectric-double-layer}}

When heat enters through the surface, the interior is free of sources,
and Eq. (11) gives the space charge
\(\rho_{th} = (\varepsilon S_{tr}/\alpha)\,\partial_{t}T\), which
compensates the surface charge of Eq. (12). For a constant flux Φ into a
half-space, with \emph{z} the depth below the surface {[}18{]},

\[T(z,t) = \frac{2\Phi}{k}\sqrt{\alpha t}\mspace{6mu} \operatorname{ierfc}\!\left( \frac{z}{2\sqrt{\alpha t}} \right),\quad\quad(13)\]

with
\(\operatorname{ierfc}(x) = e^{- x^{2}}/\sqrt{\pi} - x\, \operatorname{erfc}(x)\).
Using \((d/dx)\operatorname{ierfc}(x) = - \operatorname{erfc}(x)\),

\[\frac{\partial T}{\partial t} = \frac{\Phi}{k}\sqrt{\frac{\alpha}{\pi t}}\mspace{6mu} e^{- z^{2}/4\alpha t},\quad\quad(14)\]

so the compensating charge is a half-Gaussian whose integral over
\emph{z} is \(\varepsilon S_{tr}\Phi/k = - \sigma\). The surface charge
forms as carriers move from the interior to the surface, so the sheet
and its compensation appear together, and each body carries a neutral
double layer, the thermoelectric double layer. Its thickness, defined as
the centroid depth of the compensating charge,

\[\frac{\int_{0}^{\infty}z\, e^{- z^{2}/4\alpha t}dz}{\int_{0}^{\infty}e^{- z^{2}/4\alpha t}dz} = 2\sqrt{\frac{\alpha t}{\pi}} = L,\quad\quad(15)\]

is the thermal penetration depth of Eq. (7). The length \emph{L} plays
three roles. First, it is the mean depth of the compensating charge.
Second, it is the plate spacing of the double layer regarded as a
parallel-plate capacitor, so the potential across the layer is
\(\sigma L/\varepsilon = - S_{tr}\Phi L/k\). Third, it sets the surface
temperature: by Eq. (13), the surface rises by
\(\Delta T_{s} = \Phi L/k\), as in Eq. (2). Together, the last two show
that the potential across the double layer is the electrostatic part of
the thermoelectric shift,
\(\sigma L/\varepsilon = - S_{tr}\Delta T_{s}\), as Sec. III A requires.
The double layer is thus the means by which a conductor carries the
transport part of the shift, as band bending.

\hypertarget{c.-finite-contact}{%
\subsubsection{C. Finite contact}\label{c.-finite-contact}}

The double layer of Sec. III B assumes a laterally uniform contact with
one-dimensional heat flow, as in Ref. {[}10{]}. To include contacts of
finite size, as at asperities, and heat released below the surface, we
consider a Gaussian source in a conductor.

Consider the half-space \(z > 0\) with an insulated surface, heated from
\(t = 0\) by the source
\(s = s_{0}\exp\left( - r^{2}/2a^{2} - z^{2}/2\beta^{2} \right)\)
{[}Fig. 3(a){]} of lateral width \emph{a} and depth β. Here \emph{a}
plays the role of the contact radius, as in Sec. II D. By the image
method {[}18{]} the insulated surface is equivalent to an infinite
medium in which the source is extended evenly to \(z < 0\). The heat
kernel of the infinite medium is
\(G\!\left( \mathbf{R},u \right) = (4\pi\alpha u)^{- 3/2}\exp\left( - R^{2}/4\alpha u \right)\),
and the convolution of two Gaussians is a Gaussian whose variance is the
sum of the two variances. Heat released at time \(t - u\) has therefore
spread by time \emph{t} to the widths \(A_{u}^{2} = a^{2} + 2\alpha u\)
laterally and \(D_{u}^{2} = \beta^{2} + 2\alpha u\) in depth, with its
amplitude reduced by
\(\left( a^{2}/A_{u}^{2} \right)\left( \beta/D_{u} \right)\).
Integrating over release times,

\[T(r,z,t) = \frac{s_{0}}{\rho_{m}c}\int_{0}^{t}\frac{a^{2}}{A_{u}^{2}}\,\frac{\beta}{D_{u}}\,\exp\left( - \frac{r^{2}}{2A_{u}^{2}} - \frac{z^{2}}{2D_{u}^{2}} \right)du.\quad\quad(16)\]

\begin{figure}[!htbp]
\centering
\includegraphics[width=\linewidth,keepaspectratio]{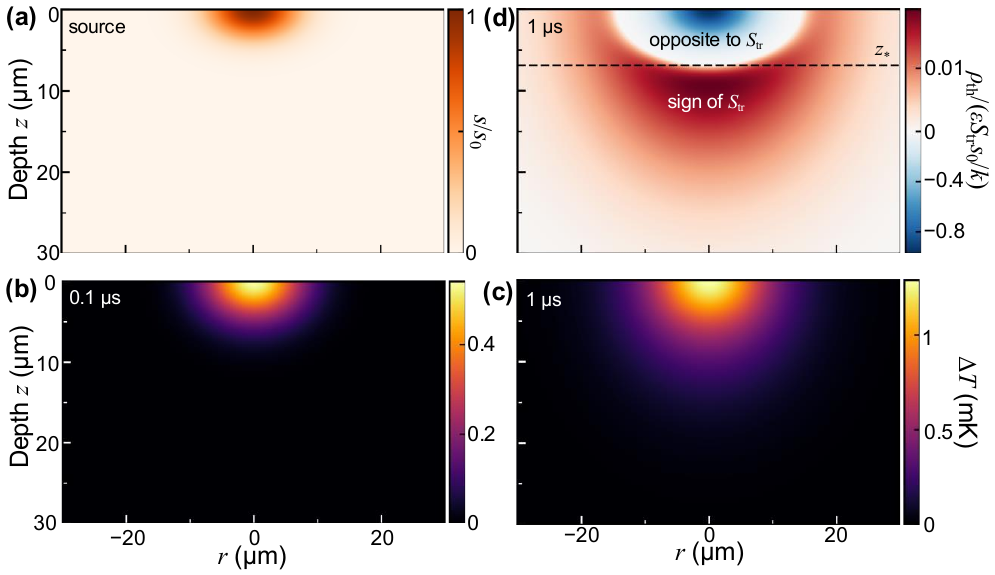}
\caption{\textbf{FIG. 3.} Heating by a Gaussian contact source in Si,
the example of Sec. III C (\(a = 5\) µm, \(\beta = a/2\), \(P = 7.9\)
µW). (a) Source profile. (b), (c) Temperature rise after 0.1 and 1 µs
from Eq. (16), on separate color scales. The electrostatic potential is
\(- S_{tr}\) times these maps. (d) Charge density at 1 µs from Eq. (17),
in units of \(\varepsilon S_{tr}s_{0}/k\). Dashed line: the depth
\(z_{*}\) of Eq. (18). The color scale is stretched on the side of the
sign of \(S_{tr}\).}
\end{figure}

When Eq. (16) is inserted into Eq. (11), the time derivative removes the
integral and leaves the integrand at \(u = t\):

\[\rho_{th} = \frac{\varepsilon S_{tr}s_{0}}{k}\left\lbrack \frac{a^{2}}{A_{t}^{2}}\frac{\beta}{D_{t}}e^{- r^{2}/2A_{t}^{2} - z^{2}/2D_{t}^{2}} - e^{- r^{2}/2a^{2} - z^{2}/2\beta^{2}} \right\rbrack.\quad\quad(17)\]

The two terms are those of Eq. (11). The first is the term in
\(\partial T/\partial t\). It follows the heat that has spread by
conduction and has the sign of \(S_{tr}\). The second is the source term
\(- s/k\), which stays where the heat is released and has the opposite
sign. The charge density is thus the difference between the spread
source and the original source, apart from the factor
\(\varepsilon S_{tr}/k\). At the center of the source the first term is
smaller than the second at all times, as stated in Sec. III A. The two
terms integrate to the same total, so the body stays neutral. On the
axis they cancel at the depth

\[z_{*}^{2} = \frac{2\ln\left\lbrack \left( A_{t}^{2}/a^{2} \right)\left( D_{t}/\beta \right) \right\rbrack}{1/\beta^{2} - 1/D_{t}^{2}}.\quad\quad(18)\]

For a source thin compared with the distance \(\sqrt{2\alpha t}\) that
the heat diffuses, the charge above this depth tends to the sheet charge
of Eq. (12).

As an example, consider a Si half-space (\(k = 130\) W m\textsuperscript{−1} K\textsuperscript{−1},
\(\rho_{m} = 2330\) kg m\textsuperscript{−3}, \(c = 700\) J kg\textsuperscript{−1} K\textsuperscript{−1}, and
\(S_{tr} = - 43\) µV K\textsuperscript{−1}, the transport part for acoustic-phonon
scattering (Sec. IV B), with relative permittivity
\(\varepsilon_{r} = 11.7\)) heated by a Gaussian source with \(a = 5\)
µm and \(\beta = a/2\) at a power
\(P = 2\pi a^{2}\beta\sqrt{\pi/2}\, s_{0}\) of \(7.9 \times 10^{- 6}\)
W, which is a mean flux \(P/\pi a^{2}\) of \(10^{5}\) W m\textsuperscript{−2}, for
\(10^{- 6}\) s. Equations (16)--(18) give a surface temperature rise of
1.3 mK on the axis, which shifts the electrostatic potential of the
surface by 0.06 µV, and \(z_{*} = 6.9\) µm. Figure 3 shows this example.
The temperature spreads from the source {[}Figs. 3(b) and 3(c){]}, and
charge opposite in sign to \(S_{tr}\) fills the source region above
\(z_{*}\), with charge of the sign of \(S_{tr}\) below it {[}Fig.
3(d){]}.

The charge thus forms a double layer of finite lateral extent, a layer
opposite in sign to \(S_{tr}\) within the source and a compensating
cloud of the sign of \(S_{tr}\) below it, while the electrostatic
potential of the surface remains \(- S_{tr}\Delta T_{s}\), as for the
uniform layer of Sec. III B.

\hypertarget{d.-insulators-compared-with-conductors}{%
\subsubsection{D. Insulators compared with
conductors}\label{d.-insulators-compared-with-conductors}}

Figure 4 compares a conductor and an insulator at a finite contact under
frictional heating. In the conductor {[}Fig. 4(a){]} the heat enters
through the surface, so the charge opposite in sign to \(S_{tr}\) forms
a sheet σ on the contact, Eq. (12), and the compensating charge of the
sign of \(S_{tr}\) spreads below it over a depth of about \emph{L}. In
Fig. 3(d) the heat is released below the surface, and the charge
opposite in sign to \(S_{tr}\) fills the source layer instead of forming
a sheet. In either case the double layer shifts the electrostatic
potential of the surface by \(- S_{tr}\Delta T_{s}\), and the chemical
potential carries the Kelvin part.

In insulators the bulk conductivity is so low, below \(10^{- 16}\) S m\textsuperscript{−1}
for PTFE {[}25{]}, that \(\tau_{d}\) exceeds \(10^{5}\) s. During the
contact time the carriers cannot redistribute over the depth that the
heat reaches. The open-circuit condition of Eq. (8) is not reached, and
no double layer forms {[}Fig. 4(b){]}. The heat acts on the chemical
potential alone. As soon as the local temperature is set (Sec. II A), a
heated surface has the chemical potential of its carriers shifted at
fixed density by \(eS_{K}\Delta T_{s}\), the same Kelvin part as in a
conductor. The electrochemical potential of the heated surface therefore
moves relative to the cold interior by \(eS\Delta T_{s}\) in a conductor
and by \(eS_{K}\Delta T_{s}\) in an insulator. In terms of
\(\widetilde{\mu} = \mu - e\phi\), the Kelvin part lies in the chemical
potential μ in both, and the transport part lies in the electrostatic
term \(- e\phi\) in a conductor, as band bending. At a contact the two
parts differ in effect. A shift in the chemical potential changes the
work function of the surface, whereas band bending moves the vacuum
level and the electrochemical potential together (Sec. IV A).

\begin{figure}[!htbp]
\centering
\includegraphics[width=\linewidth,keepaspectratio]{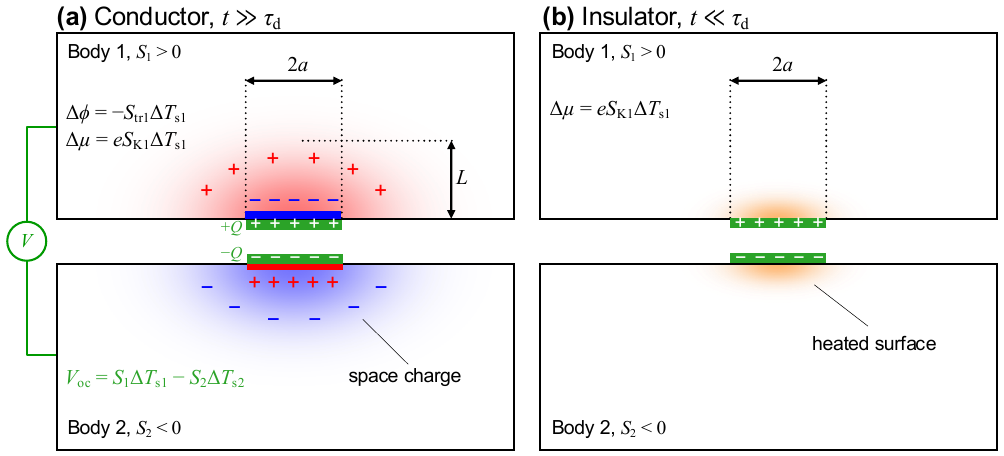}
\caption{\textbf{FIG. 4.} Thermoelectric shift of the surface potential
and charge transfer at a contact under frictional heating, for
\(S_{1} > 0\) and \(S_{2} < 0\). (a) In a conductor the transport part
of the shift, \(- S_{tr}\Delta T_{s}\), is carried by a double layer, a
surface charge σ compensated by a space charge within about \emph{L}.
(b) In an insulator, for contacts shorter than \(\tau_{d}\), no double
layer forms. In both, the Kelvin part shifts the chemical potential of
the heated surface by \(eS_{K}\Delta T_{s}\) and acts across the gap,
and the transferred charge \(\pm Q\) aligns the electrochemical
potentials of the two surfaces, so the body with the larger
\(S_{K}\Delta T_{s}\) charges positively. In the conductor the full
shift also appears as the voltage \(V_{oc}\) between the interiors (Sec.
IV D).}
\end{figure}

\hypertarget{iv.-charge-transfer-and-the-generalized-triboelectric-factor}{%
\subsection{IV. CHARGE TRANSFER AND THE GENERALIZED TRIBOELECTRIC
FACTOR}\label{iv.-charge-transfer-and-the-generalized-triboelectric-factor}}

\hypertarget{a.-thermoelectric-contact-potential}{%
\subsubsection{A. Thermoelectric contact
potential}\label{a.-thermoelectric-contact-potential}}

Each heated surface has the chemical potential of its carriers shifted
by \(eS_{K}\Delta T_{s}\) (Sec. III), in conductors and insulators
alike. This shift changes the work function of the heated surface. It
therefore appears across the gap as a thermoelectric contact potential,
in series with the intrinsic contact potential \(\Delta V_{C}\), the
difference of the effective work functions divided by \emph{e},
including surface states and adsorbates. Charge crosses the gap, by
tunneling or by hopping between surface states, until the voltage of the
transferred charge cancels the total contact potential. The
electrochemical potentials of the two surfaces are then equal, while
their chemical potentials, and hence their work functions, still differ.
The difference appears as the electrostatic voltage \emph{Q}/\emph{C}
across the gap, with \emph{C} its capacitance per unit area, so the
alignment of the electrochemical potentials and \(Q = CV\), with
\emph{V} the total potential across the gap, describe the same state.

As the surfaces separate, the capacitance falls and the charge flows
back, until tunneling stops at a cutoff distance \(z_{c}\) {[}4{]}.
Tunneling through a vacuum gap falls by about an order of magnitude per
ångström {[}26{]}, so back-flow stops within about 1 nm, and we take
\(z_{c} \approx 1\) nm. Charge held in the surface states of an
insulator tunnels back in the same way, so the same cutoff applies
{[}27{]}. Because the contact is much wider than \(z_{c}\), the gap acts
as a local parallel-plate capacitor, \(C = \varepsilon_{0}/z\) at
separation \emph{z}, and the charge that remains is that at \(z_{c}\).
For two bodies at the same temperature that are heated by friction at
their contact, the charge per unit area acquired by body 1 and retained
after separation is

\[Q_{1} \simeq \frac{\varepsilon_{0}}{z_{c}}\left( \Delta V_{C} + S_{K1}\Delta T_{s1} - S_{K2}\Delta T_{s2} \right),\quad\quad(19)\]

where \(\Delta V_{C}\) is positive when body 1 has the smaller work
function, and \(\Delta T_{si}\) is the rise of surface \emph{i} above
the temperature of its body by the frictional heat, including the heat
exchanged between the two surfaces (Sec. II C). The body with the larger
\(S_{K}\Delta T_{s}\) charges positively (Fig. 4). The rise
\(\Delta T_{s}\), taken as its mean over the contact, follows from Eq.
(7), \(\overline{\Delta T}_{s} = \tilde{h}\,\Phi a/k\), so the thermal
part of Eq. (19) contains, besides \(z_{c}\), only the heat flux, the
radius and duration of the contact, and measurable material properties.
No parameter is fitted.

In a conductor the double layer adds the transport part. Band bending
raises the vacuum level together with the electrochemical potential and
leaves the work function unchanged, so the transport part does not act
across the gap. When the electrochemical potentials of the two surfaces
align, it appears between the interiors together with the Kelvin part,
as the open-circuit voltage of a thermocouple (Sec. IV D). This voltage
charges only the capacitance between the bodies, about a picofarad for
bodies of centimeter size, which for the microvolt shifts of metals and
semiconductors (Sec. V) amounts to about \(10^{2}\) electrons. Equation
(19) therefore applies to conductors and insulators alike, and a
conductor shows in addition a voltage between the bodies.

Conductors and insulators differ also in where the charge comes from. In
a conductor the carriers of the body supply it. In an insulator the
thermoelectric force of Sec. III A acts in the same direction and brings
toward the heated surface the charge that would cross the gap. Within
the contact time \emph{t}, however, it moves only a fraction of order
\(t/\tau_{d}\) of the charge that a double layer would hold. The
transfer therefore draws on species already at the surface, in surface
states or in a more conductive surface layer: ions and radicals created
by friction {[}7{]}, defects and impurities, and adsorbed water, whose
protons and hydroxide ions act as dopants {[}6{]}. The drive is the
thermoelectric shift of the chemical potential of the species that
crosses, so in an insulator \(S_{K}\) refers to that species. For
species other than electrons that thermopower is not known, and we use
the electronic values of Ref. {[}10{]} as the estimate. The
long-standing question of whether electrons, ions, or material carry the
charge {[}1{]} then becomes a question of which species crosses the gap
and what sets its thermopower.

\hypertarget{b.-work-function-difference}{%
\subsubsection{B. Work-function
difference}\label{b.-work-function-difference}}

In the work-function picture, charge crosses between two bodies until
their Fermi levels align, driven by the difference of their work
functions {[}4{]}, as is well established for metals. The position of
the Fermi level of each body is set by a reservoir of charge, such as
surface or defect states or, for insulators, the hydrogen redox level of
Ref. {[}10{]}. One may ask whether the temperature dependence of the
work function adds a further term to Eq. (19). It does not, because the
electronic part of that dependence is the temperature dependence of the
chemical potential, which Eq. (19) already contains. The thermopower has
two parts. One is the Kelvin formula,
\(S_{K} = - (1/q)(\partial\mu/\partial T)_{n}\), with \emph{q} the
carrier charge and the derivative taken at fixed carrier density
\emph{n} {[}16{]}, and the other, \(S_{tr} = S - S_{K}\), comes from the
transport of the carriers. Charge neutrality fixes \emph{n} over
distances longer than the screening length, so in a conductor the
chemical potential carries \(S_{K}\) and the double layer carries
\(S_{tr}\) (Sec. III A). The shift \(eS_{K}\Delta T_{s}\) therefore
includes the electronic temperature dependence of the work function, and
\(\Delta V_{C}\) carries the rest of the contact potential. Thermal
expansion also changes the work function, by about \(10^{- 4}\) eV K\textsuperscript{−1}
in metals {[}28{]}, because it changes the electron density and the
surface dipole. This part is not contained in \(S_{K}\), which is taken
at fixed density, and belongs to \(\Delta V_{C}\) evaluated at the
temperature of the surface. For a rise of 100 K it is about 10 mV, small
beside contact potentials of 0.1--1 V.

For a nondegenerate semiconductor the Kelvin part can be compared with
the full thermopower. For electrons,
\(S_{K} = - (k_{B}/e)[(E_{c} - \mu)/k_{B}T + 3/2]\) and
\(S = - (k_{B}/e)[(E_{c} - \mu)/k_{B}T + 5/2 + \gamma]\), where
\(k_{B}\) is the Boltzmann constant, \(E_{c}\) the conduction-band edge,
and γ the exponent of the energy dependence of the carrier scattering
time, \(\gamma = - 1/2\) for acoustic phonons and \(\gamma = 3/2\) for
ionized impurities {[}24{]}. The transport part is the difference,
\(- (k_{B}/e)(\gamma + 1)\). With these expressions, for n-type silicon
at 300 K with \(n = 10^{15}\)--\(10^{18}\) cm\textsuperscript{−3}, \(S_{K}\) is 91--96\%
of \emph{S} with acoustic-phonon scattering and 66--82\% with
ionized-impurity scattering. In an insulator, where
\((E_{c} - \mu)/k_{B}T\) is larger, the two are closer still. The
thermopower is thus mostly the temperature dependence of the chemical
potential. We use the computed values of Ref. {[}10{]} for \(S_{K}\),
and they enter Ξ, Table II, and Figs. 6--8 in this role.

Table I summarizes the similarities and differences between charge
transfer by the work-function difference and by the thermoelectric
contact potential. The difference of work functions is measured as the
contact potential difference (CPD), which corresponds to
\(\Delta V_{C}\) in Eq. (19). To accommodate the role of friction, which
the work-function difference alone does not contain, the work-function
picture has been extended in several directions, notably through the
contact area and frictional heating {[}29{]}. In these extensions the
contact size enters only through the real area over which charge is
exchanged, and heating enters as a thermal excitation that raises the
electron energy by about \(k_{B}T\), so that electrons pass from the
hotter to the cooler body {[}30{]}. In the present theory heat acts
differently. The thermoelectric contact potential \(S_{K}\Delta T_{s}\)
is set by the thermopower and not by \(k_{B}/e\). The contact size
enters the drive itself, through the flash temperature, and the
direction is set by the sign of \(S_{K}\) and by which surface is
heated. The charge per unit area has the same form in the two, the
capacitance \(\varepsilon_{0}/z_{c}\) times the potential across the
gap, which is \(\Delta V_{C}\) in the one and
\(S_{K1}\Delta T_{s1} - S_{K2}\Delta T_{s2}\) in the other, and Eq. (19)
is their sum. The body with the smaller work function charges positively
in the first, and the body with the larger \(S_{K}\Delta T_{s}\) in the
second.

\needspace{0.42\textheight}
\textbf{Table I.} Comparison of charge-transfer mechanisms. The entries
refer to the charge per unit area, which is multiplied by the real area
of contact in all three mechanisms. The surface electric field is
treated in Sec. IV C.

\begin{longtable}[]{@{}
  >{\raggedright\arraybackslash}p{(\columnwidth - 6\tabcolsep) * \real{0.1646}}
  >{\centering\arraybackslash}p{(\columnwidth - 6\tabcolsep) * \real{0.2785}}
  >{\centering\arraybackslash}p{(\columnwidth - 6\tabcolsep) * \real{0.2785}}
  >{\centering\arraybackslash}p{(\columnwidth - 6\tabcolsep) * \real{0.2785}}@{}}
\toprule\noalign{}
\begin{minipage}[t]{\linewidth}\raggedright
\end{minipage} & \begin{minipage}[t]{\linewidth}\centering
Work-function difference {[}4,29,30{]}
\end{minipage} & \begin{minipage}[t]{\linewidth}\centering
Surface electric field {[}11{]}
\end{minipage} & \begin{minipage}[t]{\linewidth}\centering
Thermoelectric contact potential {[}present{]}
\end{minipage} \\
\midrule\noalign{}
\endhead
\bottomrule\noalign{}
\endlastfoot
Role of heat & Thermal excitation by \(k_{B}T\), linear in \emph{T} &
Surface charge \(\sigma = - \varepsilon S\Phi/k\), linear in Φ & Kelvin
shift \(eS_{K}\Delta T_{s}\), linear in \(\Delta T_{s}\) \\
\midrule\noalign{}
Role of contact size & No size factor & Size factor \emph{g} of the
field & Size factor \(\tilde{h}\) of the flash temperature \\
\midrule\noalign{}
Charge per unit area & \((\varepsilon_{0}/z_{c})\Delta V_{C}\) &
\(\varepsilon_{1}\varepsilon_{2}/{(\varepsilon_{1} + \varepsilon_{2})}\,\times\)
\({(g_{1}S_{1}\Phi_{1}/k_{1} - g_{2}S_{2}\Phi_{2}/k_{2})}\) &
\((\varepsilon_{0}/z_{c})\,\times\)
\({(S_{K1}\Delta T_{s1} - S_{K2}\Delta T_{s2})}\) \\
\midrule\noalign{}
Charge transfer direction & Smaller work function charges positively &
Larger \(gS\Phi/k\) charges positively & Larger \(S_{K}\Delta T_{s}\)
charges positively \\
\end{longtable}

\hypertarget{c.-surface-electric-field}{%
\subsubsection{C. Surface electric
field}\label{c.-surface-electric-field}}

Reference {[}11{]} took a different drive, the surface electric field
that the surface charges produce at the contact, cancelled by the
transferred charge (Table I). Over a laterally uniform contact each
double layer is neutral, and its field vanishes outside it {[}13{]}. At
a contact of finite radius the compensating charge spreads laterally as
well as in depth, and a fringing field remains. We write the normal
field just outside the center of the contact as

\[E = \frac{\sigma}{2\varepsilon}\, g\!\left( \frac{a}{L} \right),\quad\quad 0 \leq g \leq 1.\quad\quad(20)\]

A disk-dipole model, a sheet σ and a compensating disk −σ at depth
\emph{L}, gives

\[g_{disk} = \frac{L}{\sqrt{L^{2} + a^{2}}}.\quad\quad(21)\]

With the full three-dimensional compensating charge,
\(\rho_{th} = - 2\sigma\int_{disk}^{}G\, dA\) with the heat kernel
\emph{G} of Sec. III C evaluated at the heating time, and with polar
coordinates \((R,\theta)\) about the center of the disk, θ measured from
the depth axis,

\[g = 1 - 2\int_{0}^{\pi/2}\int_{0}^{\infty}F_{d}(R,\theta)\sin\theta\cos\theta\, dR\, d\theta,\quad\quad F_{d} = \int_{disk}^{}G\, dA\quad\quad(22)\]

(Appendix A). The factor approaches 1 for \(a \lesssim L/2\), falls to
0.86 at \(a = L\), and approaches \(L/a\) for \(a \gg L\). Figure 5
compares \emph{g} with the size factor \(\tilde{h}\) of the flash
temperature. The two have the same shape and the same limit \(L/a\) at
broad contacts, because the fringing field scales as the dipole moment
per unit area, σ\emph{L}, that is, as the surface potential, divided by
\emph{a}.

\begin{figure}[!htbp]
\centering
\includegraphics[width=3.4in,keepaspectratio]{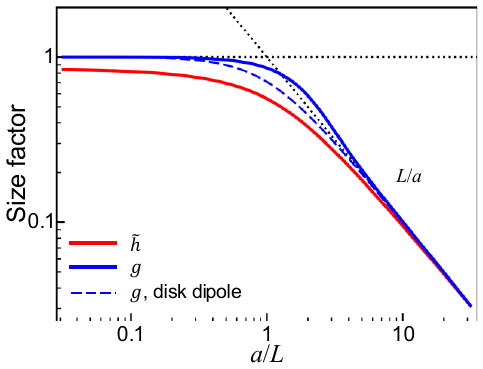}
\caption{\textbf{FIG. 5.} Size factors of the two mechanisms as a
function of \(a/L\). Red: the size factor \(\tilde{h}\) of the flash
temperature, Eq. (7), which sets the potential across the gap, Eq. (19).
Blue: the size factor \emph{g} of the surface electric field from the
three-dimensional heat equation, Eq. (22) (solid), and the disk-dipole
model, Eq. (21) (dashed). Both approach \(L/a\) for \(a \gg L\)
(dotted). The shapes agree, but the charge driven by the field, Eq.
(23), is smaller than Eq. (19) by about \(\varepsilon_{r}z_{c}/2a\).}
\end{figure}

Cancelling this field with a transferred sheet, and including the
dielectric response of both bodies through image charges {[}31{]}, gives
the charge acquired by body 1,

\[Q_{E} = \frac{\varepsilon_{1}\varepsilon_{2}}{\varepsilon_{1} + \varepsilon_{2}}\left( g_{1}\frac{S_{1}\Phi_{1}}{k_{1}} - g_{2}\frac{S_{2}\Phi_{2}}{k_{2}} \right),\quad\quad g_{i} = g\!\left( \frac{a}{L_{i}} \right),\quad\quad(23)\]

which for \(g_{1} = g_{2} = 1\) and
\(\varepsilon_{1} = \varepsilon_{2}\) is half the difference of the
surface charges, Eq. (4) of Ref. {[}11{]}. Because \emph{g} and
\(\tilde{h}\) share their limits, its polarity is that of Eq. (19) in
both limits, but its magnitude is not. With σ taken from the full
\emph{S}, as in Ref. {[}11{]},
\(\sigma L/\varepsilon = - S\Delta T_{s}\), and the ratio of Eq. (23) to
Eq. (19) is about \(\varepsilon_{r}z_{c}/2a\) for small and broad
contacts alike, of order \(10^{- 3}\) for \(a = 1\) µm. In a conductor,
whose double layer carries only \(S_{tr}\), the ratio is smaller still
by \(S_{tr}/S_{K}\). For PTFE against nylon at \(\Phi = 10^{4}\) W m\textsuperscript{−2}
and \(a = 1\) µm, Eq. (19) gives 2.5 µC m\textsuperscript{−2} for \(t = 1\) µs and 6.5 µC
m\textsuperscript{−2} for 1 ms, while Eq. (23), which assumes as Ref. {[}11{]} did that
the double layer forms, gives 0.005 and 0.010 µC m\textsuperscript{−2}. The field is weak
because it acts through the dielectric over the depth \emph{L} or the
radius \emph{a}, whereas the potential acts across a gap of about 1 nm.
The permittivities of the bodies enter Eq. (23) but not Eq. (19). The
transfer is therefore set by Eq. (19), and Eq. (23), the mechanism of
Ref. {[}11{]}, is a correction of order \(10^{- 3}\).

\hypertarget{d.-generalized-triboelectric-factor}{%
\subsubsection{D. Generalized triboelectric
factor}\label{d.-generalized-triboelectric-factor}}

Equation (19) suggests a single material indicator that sets both the
polarity and the thermal part of the transfer. For equal heat flux Φ
into the two bodies, the mean rise of Eq. (7) is proportional to Φ. We
define the generalized triboelectric factor Ξ of body \emph{i} as the
Kelvin shift of its surface per unit heat flux,

\[\Xi_{i} \equiv \frac{S_{Ki}\overline{\Delta T}_{si}}{\Phi} = {\tilde{h}}_{i}\,\frac{aS_{Ki}}{k_{i}},\quad\quad{\tilde{h}}_{i} = \tilde{h}\!\left( \frac{a}{L_{i}} \right),\quad\quad L_{i} = 2\sqrt{\frac{\alpha_{i}t}{\pi}},\quad\quad(24)\]

so that the thermal part of Eq. (19) becomes

\[Q_{1} = \frac{\varepsilon_{0}}{z_{c}}\,\Phi\,\left( \Xi_{1} - \Xi_{2} \right).\quad\quad(25)\]

The body with the larger Ξ charges positively, and the difference of the
two factors sets the amount. Ξ contains neither the heat flux nor a
temperature, only material properties and the radius and duration of the
contact, and it has units of V m\textsuperscript{2} W\textsuperscript{−1}. When the heat divides unequally
(Sec. II), the indicator of body \emph{i} is \(\Xi_{i}\Phi_{i}\).

\textbf{Small contacts.} For \(a \ll L\),
\(\tilde{h} \rightarrow 8/3\pi\) and

\[\Xi \simeq \frac{8}{3\pi}\,\frac{aS_{K}}{k}.\quad\quad(26)\]

The flash temperature is limited by three-dimensional spreading, and the
order is that of \(S_{K}/k\). Because the transfer follows the surface
temperature, it saturates in the same way, after a time of order
\(a^{2}/\alpha\) {[}Fig. 2(a){]}.

\textbf{Broad contacts.} For \(a \gg L\), \(\tilde{h} \rightarrow L/a\),
the flash temperature is the one-dimensional \(\Phi L/k\), and

\[\Xi \simeq 2\sqrt{\frac{t}{\pi}}\,\xi,\quad\quad\xi = \frac{S_{K}}{\sqrt{\rho_{m}ck}}.\quad\quad(27)\]

Apart from a factor common to all materials, Ξ reduces to the
triboelectric factor ξ of Ref. {[}10{]}, with \(S_{K}\) in place of
\emph{S}, which was derived for an infinite contact with one-dimensional
heat flow, precisely this limit.

The two limits differ by a factor \(\sqrt{\alpha}\). Figure 6 shows the
two limits and \(\sqrt{\alpha}\) for the fourteen materials of Ref.
{[}10{]}, with values in Appendix B. \(\sqrt{\alpha}\) spans only a
factor of 30, while \(S/k\) spans seven orders of magnitude and both
signs. The two orders are identical: none of the 91 pairs is reversed.
Most of the polymers have \(\alpha \approx 1\)--\(3 \times 10^{- 7}\) m\textsuperscript{2}
s\textsuperscript{−1}, and where α is larger, as for wool, cellulose, Al, and Si, \(S/k\)
is well separated from that of the neighbors. For these materials the
series ordered by Ξ is therefore independent of contact size and agrees
with that found in Ref. {[}10{]}.

\begin{figure}[!htbp]
\centering
\includegraphics[width=\linewidth,keepaspectratio]{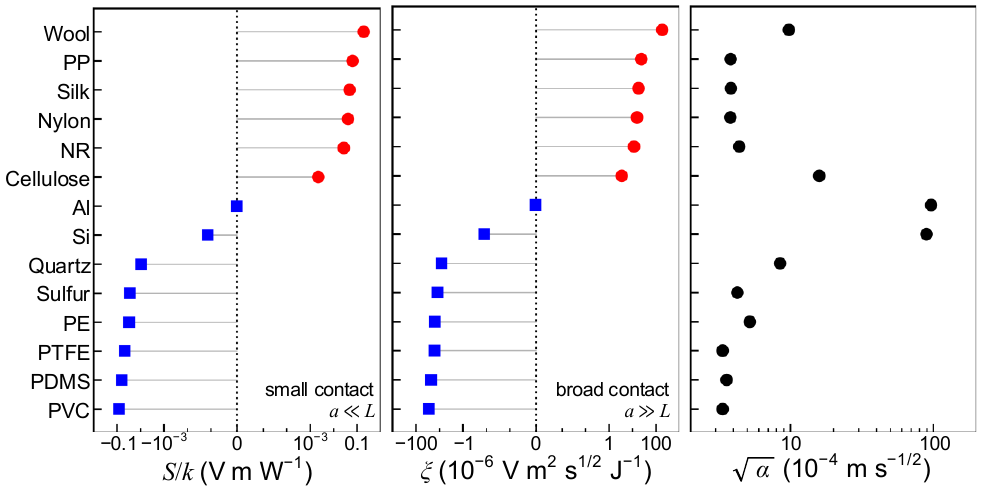}
\caption{\textbf{FIG. 6.} The two limits of the generalized
triboelectric factor, \(S/k\) and ξ, with the values of \emph{S} used
for \(S_{K}\), and the square root of the thermal diffusivity for the
fourteen materials of Ref. {[}10{]} (values in Table II), on signed
logarithmic scales. The order is the same in both limits.}
\end{figure}

\textbf{Infinite contacts, conductors, and closed circuits.} The Kelvin
part acts across the gap whatever the size of the contact, because it
changes the work function of the heated surface itself. The transport
part does not. In a conductor each double layer moves the
electrochemical potential of its surface and the vacuum level together,
so when the electrochemical potentials of the facing surfaces align, the
difference \(- \Delta\left( S\Delta T_{s} \right)\), with
\(\Delta\left( S\Delta T_{s} \right) = S_{1}\Delta T_{s1} - S_{2}\Delta T_{s2}\),
appears between the interiors, as the open-circuit voltage of a
thermocouple whose hot junction is the contact. This holds for the
infinite contact of Refs. {[}10,11{]} as for a finite one. When the
bodies are connected through an external circuit, the measured voltage
is likewise the difference of electrochemical potentials between their
interiors, \(- \Delta\left( S\Delta T_{s} \right)\). The intrinsic
contact potential does not appear, because in equilibrium the
electrochemical potentials of the interiors are equal. For equal heat
flux the voltage is ordered by ξ with the full \emph{S}. Thermoelectric
microscopy {[}32,33{]} measures this quantity, it contributes to
tribovoltaic currents {[}34,35{]}, and it governs photothermoelectric
voltages {[}36,37{]}. The ordering of surface potentials by ξ in Ref.
{[}10{]} is therefore the indicator for closed circuits, and Ξ, with
\(S_{K}\), the indicator for the charge that crosses the gap.

\hypertarget{v.-magnitude-of-the-transfer}{%
\subsection{V. MAGNITUDE OF THE
TRANSFER}\label{v.-magnitude-of-the-transfer}}

For PTFE and nylon the measured transfer is about 3 µC m\textsuperscript{−2} {[}38{]}.
Reference {[}11{]} reached this scale through the surface electric
field, Eq. (23) with \(g_{1} = g_{2} = 1\), with the frictional energy
introduced in Ref. {[}10{]}, 0.01 J m\textsuperscript{−2} released every 1 ns, a flux of
\(5 \times 10^{6}\) W m\textsuperscript{−2} into each body. This input corresponds to a
frictional power \(\mu_{f}pv\) per unit area, with \(\mu_{f}\) the
friction coefficient, \emph{p} the real contact pressure, and \emph{v}
the sliding speed. With \(\mu_{f} = 0.1\) and \emph{v} = 10 cm s\textsuperscript{−1} as
assumed in Ref. {[}11{]}, it requires a pressure of about 1 GPa, well
above the yield pressure of polymers.

To compare the scale, we apply Eq. (19) to a single asperity. The
experiment is not such a contact: the charge is measured per apparent
area, over many asperities and repeated contacts {[}38{]}. The
comparison therefore concerns the order of magnitude only. The heat
dissipated at an asperity, by sliding or by adhesive hysteresis, is much
weaker than the flux assumed in Refs. {[}10{]} and {[}11{]}. With
\(\mu_{f} \approx 0.3\), \emph{p} of 10--100 MPa set by the yield
pressure of the polymer {[}39{]}, and \emph{v} of 1--10 mm s\textsuperscript{−1}, the
frictional power \(\mu_{f}pv\) is
\(3 \times 10^{3}\)--\(3 \times 10^{5}\) W m\textsuperscript{−2}, half of which enters
each body, and an asperity of radius 1 µm stays in contact for
\(a/v \approx 0.1\)--1 ms {[}21{]}. As a consistency check, Eq. (19)
with \(z_{c} = 1\) nm and the flash temperatures of Eq. (7) gives the
measured value for \(a = 1\) µm with \(\Phi \approx 5 \times 10^{3}\) W
m\textsuperscript{−2} at these contact times, within the range of heat dissipated at
asperities. The required difference
\(\left| S_{K1}\Delta T_{s1} - S_{K2}\Delta T_{s2} \right|\) is only
about 0.3 mV, a rise of about 15 mK, and PTFE charges negatively, as
observed.

Figure 7 shows the charge transferred between PTFE and nylon, from the
thermal part of Eq. (19), at heat fluxes of \(5 \times 10^{3}\) and
\(10^{4}\) W m\textsuperscript{−2}. For a contact of radius 1 µm the charge grows as
\(\sqrt{t}\) and saturates after a time of order \(a^{2}/\alpha\), about
10 µs {[}Fig. 7(a){]}. At the contact times of 0.1--1 ms it has reached
91\%--97\% of the saturated value. The saturated charge is proportional
to \emph{a}, and the measured value corresponds to contacts of radius
0.45--0.90 µm {[}Fig. 7(b){]}. Experiments that vary the contact time
and the contact size can test both dependences. Although the experiment
of Ref. {[}38{]} is not a single contact, its trends resemble these. The
charge rises steeply over the first contacts and then approaches
saturation. With the number of contacts read as time, as in the pulse
train of Ref. {[}10{]}, this is the course of Fig. 7(a). The saturated
charge is proportional to the applied force, as expected if the real
area of contact, which multiplies the charge per unit area, grows with
the load {[}39{]}.

\begin{figure}[!htbp]
\centering
\includegraphics[width=\linewidth,keepaspectratio]{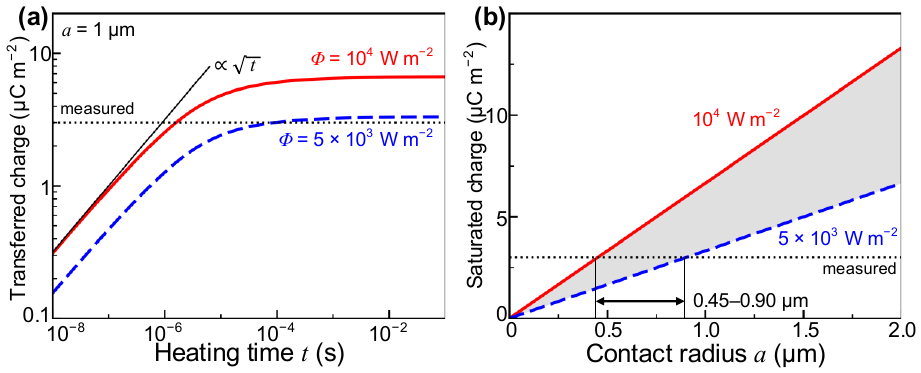}
\caption{\textbf{FIG. 7.} Charge transferred between PTFE and nylon by
the thermal part of Eq. (19), with \(z_{c} = 1\) nm and the heat divided
equally. (a) Charge acquired by nylon as a function of the heating time
for a contact of radius 1 µm at two heat fluxes. Thin line: the
\(\sqrt{t}\) growth of a broad contact, Eq. (27). (b) Saturated charge,
from Eq. (26), as a function of the contact radius between the same two
fluxes (gray), with the radii that give the measured value (arrow).
Dotted lines: the measured value, about 3 µC m\textsuperscript{−2} {[}38{]}.}
\end{figure}

After separation the transferred charge stays on the insulators, and the
voltage between the surfaces grows with the gap \emph{d} as
\(V = (Q/\varepsilon_{0})\lbrack a + d - \sqrt{a^{2} + d^{2}}\rbrack\)
on the axis of a contact of radius \emph{a}. For PTFE and nylon the
voltage rises from the 0.3 mV of the thermoelectric contact potential to
\(Qa/\varepsilon_{0}\), about 0.3 V for \(a = 1\) µm. The millivolt
potential that drives the transfer is thus amplified by \(a/z_{c}\) on
separation, and by correspondingly more where the charge covers a
broader area. The adhesion and discharge that follow depend on how the
charge is distributed over the surface {[}11{]}, which the present
theory does not determine.

Equation (19) also applies to collisions between grains. The kinetic
energy lost in a collision is dissipated over the Hertz contact time, of
order 1 µs for sub-millimeter grains {[}22{]}, as a flux of
\(10^{5}\)--\(10^{6}\) W m\textsuperscript{−2}. For a polymer \(L \approx 0.4\) µm at 1 µs
(Sec. II D), so contact radii of micrometers are broad and the
one-dimensional flash temperature applies. With \(b \approx 400\) W
s\textsuperscript{1/2} m\textsuperscript{−2} K\textsuperscript{−1}, as for polystyrene {[}40{]}, the flux
raises the surface by 0.3--3 K, and for \(S_{K} = 10\) mV K\textsuperscript{−1} the Kelvin
shift is 3--30 mV. Between grains of identical material only the
difference survives (Sec. VI B). The curvature of the smaller grain
makes its surface hotter by a few tenths of a per cent for grains of 100
µm {[}41{]}, 1--10 mK, which gives through Eq. (19) with \(z_{c} = 1\)
nm 0.1--1 µC m\textsuperscript{−2}, about 0.5--5 electrons per µm\textsuperscript{2}, on the contact. A
grain collects such charges over many collisions at different points of
its surface, and in a granular flow this accumulation brings the charge
of the smaller grains to a few tenths of a µC m\textsuperscript{−2} {[}41{]}, within an
order of magnitude of that measured for identical grains {[}15{]}.

For metals \(S_{K}\), like \emph{S}, is a few microvolts per kelvin or
less, and the expansion term of Sec. IV B is about \(10^{- 4}\) V K\textsuperscript{−1}.
Both are negligible beside contact potentials of 0.1--1 V, as in the
classic experiments {[}4{]}. Semiconductors have larger \emph{S} but
also large effusivities. For Si (\(S = - 1.8\) mV K\textsuperscript{−1},
\(S_{K} \approx 0.98S\), \(b = 1.5 \times 10^{4}\) W
s\textsuperscript{1/2} m\textsuperscript{−2} K\textsuperscript{−1}) a flux of \(10^{5}\) W m\textsuperscript{−2} for 1 µs at a
broad contact raises the surface by about 8 mK, which gives about 13 µV
across the gap and 14 µV between the interiors. The thermal term
therefore matters chiefly in insulators, whose low effusivity and large
\emph{S} make the shift large.

The interfacial thermal conductance κ changes how much heat crosses the
interface, but under ordinary friction it does not change the polarity.
The exchange flux \(\Phi_{x}\) of Eq. (6) carries heat from the hotter
surface, that of the body with the lower effusivity, to the cooler one.
It draws the two flash temperatures together but does not reverse their
difference. For a pair whose thermopowers have opposite signs, such as
PTFE and nylon, it hardly changes the transfer. We take the interfacial
thermal conductance of a dry, rough contact to be low, of order
\(10^{3}\)--\(10^{5}\) W m\textsuperscript{−2} K\textsuperscript{−1}, the weak-coupling range considered in
Ref. {[}10{]}, unless the surfaces conform closely (Sec. VI A). \emph{B}
then stays below about 1 up to 1 ms for \(\kappa \approx 10^{4}\) W m\textsuperscript{−2}
K\textsuperscript{−1} and up to about 10 µs for \(10^{5}\) W m\textsuperscript{−2} K\textsuperscript{−1} (Sec. II C), and the
exchange is a correction to the equal division. At an asperity of radius
1 µm or less, \emph{B} cannot exceed about 0.7 for polymers at
\(10^{5}\) W m\textsuperscript{−2} K\textsuperscript{−1} (Sec. II D), so there the exchange stays a
correction however long the contact lasts.

\hypertarget{vi.-two-puzzles}{%
\subsection{VI. TWO PUZZLES}\label{vi.-two-puzzles}}

Two observations resist any ranking by a single material property:
cyclic series and charging between identical materials. The theory
offers clues to both.

\hypertarget{a.-cyclic-series}{%
\subsubsection{A. Cyclic series}\label{a.-cyclic-series}}

In a cyclic triboelectric series, material A charges positively against
B, B against C, and C against A. Such cycles have been reported since
the early twentieth century {[}14{]}, and neither a work function nor ξ
can produce one. In the present theory the order set by the thermal term
of Eq. (19) depends on the contact in two ways. The first is the thermal
contact. In weak thermal contact, \(B \lesssim 1\), materials are
ordered by Ξ. In intimate contact, \(B \gg 1\), the two flash
temperatures become nearly equal, and Eq. (19) orders them by \(S_{K}\)
itself. The second is the contact size. Within Ξ the order follows
\(S_{K}/k\) at contacts smaller than \emph{L} and ξ at broader ones
(Sec. IV D). The size also sets the thermal contact, because \emph{B} at
a small contact is proportional to \(\kappa a\) (Sec. II D). The same
pair of surfaces is then in weak thermal contact at a small asperity and
in intimate contact over a broad conforming area.

A pair whose thermopowers have opposite signs keeps its polarity under
all these conditions. A cycle can therefore arise only within a group of
one sign whose orders differ, and only if different pairs touch under
different conditions. Under ordinary friction most pairs are in weak
contact and follow Ξ (Sec. V), so cycles should be exceptional and
should depend on how the samples are prepared and pressed.

For the fourteen materials of Fig. 6 the orders by \(S/k\) and by ξ
coincide (Sec. IV D), so a cycle among them needs at least one pair in
intimate contact, such as a soft elastomer pressed against a smooth
glass. The orders by Ξ and by \emph{S} differ within both groups. Figure
8(a) shows a cycle among quartz, PTFE, and PDMS in the negative group.
Quartz charges positively against PTFE in weak contact, PTFE against
PDMS in either limit, and PDMS against quartz when the soft elastomer
conforms to the glass, which closes the cycle. In the positive group,
wool falls from the top to the bottom in intimate contact. The
thermopowers of the three materials in the cycle differ by less than
10\%, comparable to the uncertainty of the computed values of Ref.
{[}10{]}, so this example illustrates the mechanism rather than predicts
a measured cycle. A change of the order within one group with load,
cleanliness, or humidity, which change κ, would test this mechanism.

The intrinsic contact potential \(\Delta V_{C}\) offers a further route.
It is ordered by the effective work function, and \(\Delta V_{C}\) and
the thermal term are each transitive. The thermal term, however, grows
with the heat flux and, at small contacts, with the contact radius,
whereas \(\Delta V_{C}\) does not. The weights of the two terms
therefore differ from pair to pair, and their sum can be cyclic, in the
spirit of the multiple-species argument of Ref. {[}42{]}. A cycle of
this origin likewise requires pairs that touch under different
conditions.

\begin{figure}[!htbp]
\centering
\includegraphics[width=\linewidth,keepaspectratio]{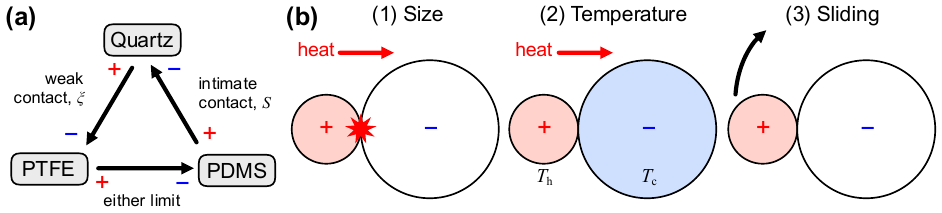}
\caption{\textbf{FIG. 8.} (a) A cyclic series among quartz, PTFE, and
PDMS. Each arrow points from the body that charges positively, and the
label gives the thermal contact and the order that applies. (b) Three
sources of unequal heating between bodies of identical material, with
polarities shown for \(S > 0\): (1) the smaller body runs hotter, and
the exchange moves heat to the larger body; (2) collisions heat small
grains more, and heat flows from the small, hot grain to the large, cold
one; (3) the contact point sweeps the larger body faster, and unheated
surface of the larger body keeps entering the contact. In each case the
surface of the smaller body (light red) runs hotter, and the smaller
body takes the sign of \emph{S}.}
\end{figure}

\hypertarget{b.-identical-materials}{%
\subsubsection{B. Identical materials}\label{b.-identical-materials}}

A ranking by any material property predicts no transfer between two
bodies of the same material, yet grains of identical material charge
according to their size {[}15{]}. For two bodies of one material at the
same temperature, the transfer from equally divided heat cancels, and
only unequal heating survives. If the bodies are also at different
temperatures \(T_{1}\) and \(T_{2}\), the chemical potential of each
follows its temperature through \(S_{K}\) (Sec. IV B), which adds
\(S_{K}(T_{1} - T_{2})\) to the potential of Eq. (19). Together,

\[Q_{1} \simeq \frac{\varepsilon_{0}S_{K}}{z_{c}}\left( T_{1} - T_{2} + \Delta T_{s1} - \Delta T_{s2} \right) = \frac{\varepsilon_{0}S_{K}}{z_{c}}\left( T_{s1} - T_{s2} \right),\quad\quad(28)\]

where \(T_{si} = T_{i} + \Delta T_{si}\) is the temperature of surface
\emph{i} during the contact. The body whose surface runs hotter takes
the sign of \(S_{K}\), which for insulators and nondegenerate
semiconductors is that of \emph{S}. A local temperature difference
between surfaces of different curvature was also proposed as the origin
of this charging in Ref. {[}30{]}, with the hotter body positive. Three
sources of unequal heating act in the same direction, each making the
surface of the smaller body the hotter one {[}Fig. 8(b){]}:

\begin{enumerate}
\def\labelenumi{\arabic{enumi}.}
\tightlist
\item
  \textbf{Size-dependent confinement.} At equal heat, the surface of the
  smaller body becomes slightly hotter. For bodies of radius \emph{R}
  the correction is of order \(L/R\), a few tenths of a per cent for
  grains of 100 µm at the Hertz contact time. It is worked out for
  spheres in Ref. {[}41{]}. The exchange across the contact (Sec. II C)
  moves heat from the smaller to the larger body and reduces the
  difference of the surface temperatures without reversing it.
\item
  \textbf{Heat exchange between bodies at different temperatures.} Each
  collision deposits a similar heat in the two grains, and the
  temperature rise of a grain is inversely proportional to its volume,
  so small grains become hotter than large ones. At the next contact the
  two surfaces start at the temperatures of their bodies. The exchange
  flux \(\Phi_{c}\) of Sec. II B cools the surface of the hot grain and
  warms that of the cold one, and the interfacial step
  \(\Delta T_{i} = \Phi_{c}/\kappa\) remains between them. Equation (28)
  then gives
  \(Q_{1} \simeq \left( \varepsilon_{0}S_{K}/z_{c} \right)\Delta T_{i}\)
  for the hot grain, with a magnitude set by the step.
\item
  \textbf{Sliding asymmetry.} In an oblique contact the contact point
  sweeps the larger body faster, so unheated surface of the larger body
  keeps entering the contact {[}43{]}. The larger body receives more
  heat, but its surface stays cooler.
\end{enumerate}

The estimate of Sec. V shows that a difference of a few tenths of a per
cent, accumulated over many collisions, suffices for the observed scale,
so the difficulty for identical materials is the cancellation, not the
magnitude. The three sources above differ in magnitude. The first and
third act within a single collision. The first leaves a few tenths of a
per cent of the flash temperature, about 1--10 mK for the fluxes of Sec.
V. The second acts with the full temperature difference between the
grains, provided the interfacial thermal conductance is small enough for
the temperature step to persist during the contact. For quartz at 1 µs
the step is 88\% of the temperature difference for \(\kappa = 10^{5}\)
and 38\% for \(10^{6}\) W m\textsuperscript{−2} K\textsuperscript{−1} (Sec. II B), which gives about 100 and
45 µC m\textsuperscript{−2} per kelvin before breakdown on separation is considered.
Whether this source competes depends on how far the grains differ in
temperature. In a granular flow cooled by air the grains settle a few
millikelvin above the gas, so the first source dominates, whereas weaker
cooling, as at reduced gas pressure, lets the second take over {[}41{]}.

If nominally identical surfaces differ in \emph{S}, for example through
adsorbates or history, a first-order transfer is restored. In the
isolated-pair experiments, a polyethylene pair exchanged no measurable
charge, whereas sulfonating one polystyrene surface raised the exchange
tenfold {[}44{]}. For granular media Eq. (28) implies that the size
polarity reverses with the sign of \emph{S}, which n- and p-type powders
of one material can test. The collision statistics are treated in Ref.
{[}41{]}.

\hypertarget{vii.-discussion}{%
\subsection{VII. DISCUSSION}\label{vii.-discussion}}

The theory gives the drive of the transfer, the thermoelectric contact
potential, and the charge that aligns the electrochemical potentials of
the two surfaces. Through a single relation with no fitted parameter, it
connects observations that have been treated separately: the order of
the triboelectric series, the magnitude of the transferred charge, its
dependence on the size and duration of the contact, and the different
behavior of conductors and insulators. It also suggests how a series can
become cyclic and why identical materials charge.

The same relation offers a clue to why published series disagree and why
charging is hard to reproduce {[}1--3,5{]}. The material properties
\emph{S}, \emph{k}, and \(\rho_{m}c\) enter Ξ, but the transfer in Eq.
(19) also depends on the heat flux, the size and duration of the
contact, the interfacial thermal conductance, and the intrinsic contact
potential. None of these is a property of the material alone. They vary
with load, sliding speed, roughness, cleanliness, humidity, and the
history of the surfaces. Pairs whose thermopowers have opposite signs
keep their thermal order under such changes, whereas neighbors within a
group of one sign can exchange places. On this view the coarse order of
the series belongs to the materials and its fine order to the contact,
which suggests that a series is defined only together with the
conditions of the contact.

The theory is nevertheless not a complete account of triboelectric
charging. It does not describe how fast the charge crosses the gap,
which species carries it, how the transferred charge spreads over the
apparent area of a rough contact, or how much survives discharge and
leakage after separation. Material transfer, surface morphology, contact
history {[}5{]}, and the other mechanisms noted in Sec. I act alongside
the thermoelectric drive and may dominate where little heat is
dissipated. We therefore do not expect Eq. (19) to account for every
experiment, and experiments whose conditions differ from those assumed
here need a separate analysis.

The inputs are also uncertain. The thermopower of an insulator is seldom
measured, and we have used computed values {[}10{]}. These are bulk
values, whereas the transfer depends on the thermopower of the surface.
Adsorbed water, surface states, and oxide layers can make the two
differ. The thermopower may also vary within the heated depth, and how
to treat this variation is an open question. The gap \(z_{c}\), the
equal division of the heat, and the interfacial thermal conductance are
likewise estimates. These uncertainties affect the fine order of the
series and the magnitude more than the coarse order.

Even so, the predictions are specific, and they can be tested where the
inputs are measured independently. In doped semiconductors, where the
thermopower is known and changes sign between \emph{n} and \emph{p}
type, the charge that remains after separation should follow
\(S_{K1}\Delta T_{s1} - S_{K2}\Delta T_{s2}\) and reverse with the
doping. The open-circuit voltage between the bodies during sliding
should follow \(S_{1}\Delta T_{s1} - S_{2}\Delta T_{s2}\), with the same
sign. The two measurements weigh the Kelvin and transport parts
differently, so together they test how \emph{S} divides. Pairs of one
semiconductor without a junction, or heating without friction, separate
this voltage from that of carriers excited at a Schottky junction
{[}35{]}. For a single contact of known size the charge should grow as
\(\sqrt{t}\) and saturate after \(a^{2}/\alpha\) at a value proportional
to the heat flux and to the radius (Fig. 7). Between identical materials
the body whose surface is hotter should take the sign of \emph{S}.
Within a group of materials with \emph{S} of one sign, the order should
change with the load and the humidity, which change the thermal contact.

\hypertarget{viii.-conclusion}{%
\subsection{VIII. CONCLUSION}\label{viii.-conclusion}}

We have developed a thermoelectric theory of the triboelectric series
and charging, valid for heat from friction or from a temperature
difference, for finite contacts smaller or broader than the thermal
penetration depth, and for conductors and insulators. Heat shifts the
electrochemical potential of each surface relative to its interior. The
Kelvin part of the shift, \(eS_{K}\Delta T_{s}\), lies in the chemical
potential in conductors and insulators alike and acts across the gap as
a temperature-dependent contact potential, and charge crosses until the
electrochemical potentials of the surfaces align. In conductors a
thermoelectric double layer also carries the transport part, and the
full shift \(eS\Delta T_{s}\) appears between the interiors, as in a
thermocouple. The contact size enters through the flash temperature, and
a single factor, Ξ, predicts both the polarity and the amount of
transfer, with the limits \(S_{K}/k\) at small contacts and ξ at broad
ones. Through the interfacial thermal conductance and unequal heating,
the theory also offers clues to cyclic series and to charging between
identical materials. Because the transfer depends on the conditions of
the contact as well as on the materials, the theory suggests why the
fine order of the series is hard to reproduce. Since Ξ involves only
measurable quantities, the theory can be tested where they are known.

\hypertarget{acknowledgments}{%
\subsection{ACKNOWLEDGMENTS}\label{acknowledgments}}

This work was supported by the Grand Challenge 30 program from the
College of Natural Sciences, KAIST and by the National Research
Foundation of Korea (NRF) grant funded by the Korea government (MSIT)
(RS-2026-25595872).

\hypertarget{ai-use-disclosure}{%
\subsection{AI USE DISCLOSURE}\label{ai-use-disclosure}}

The authors used Claude (Anthropic; Opus 5.5, Opus 5.6, and Fable 5.2),
GPT-6.3 Astra (OpenAI), and Gemini 4 Neon (Google) to check derivations
and numerical estimates, to write the scripts for the calculations and
plots, and to draft and edit the text. The authors directed this use,
verified all equations and numbers, and take full responsibility for the
content.

\hypertarget{appendix-a-numerical-evaluation-of-the-size-factors}{%
\subsection{APPENDIX A: NUMERICAL EVALUATION OF THE SIZE
FACTORS}\label{appendix-a-numerical-evaluation-of-the-size-factors}}

The size factor \(\tilde{h}\) of Eq. (7) follows from the surface
temperature of a disk heated by a uniform flux,
\(T(r,0,t) = (\Phi a/k)\int_{0}^{\infty}J_{0}(qr)J_{1}(qa)\, \operatorname{erf}\!\left( q\sqrt{\alpha t} \right)dq/q\)
{[}18{]}, averaged over the disk, and was evaluated by quadrature. On
the axis the integral has the closed form
\(T(0,0,t) = (\Phi L/k)\left\lbrack 1 - \sqrt{\pi}\, \operatorname{ierfc}\!\left( a/\sqrt{\pi}L \right) \right\rbrack\),
which we used as a check.

The size factor \emph{g} of Eq. (22) was evaluated on a polar grid about
the center of the disk, with the lateral integral of the heat kernel
written in terms of the modified Bessel function \(I_{0}\). We checked
that \(g \rightarrow 1\) as \(a \rightarrow 0\) and that
\(g \rightarrow 0\) as \(a \rightarrow \infty\), where the compensating
charge reduces to the one-dimensional profile. The disk-dipole model of
Eq. (21) reproduces the result within the difference shown in Fig. 5.

\hypertarget{appendix-b-material-properties}{%
\subsection{APPENDIX B: MATERIAL
PROPERTIES}\label{appendix-b-material-properties}}

\needspace{0.5\textheight}
\textbf{Table II.} Material properties from Ref. {[}10{]} and the two
limits of the generalized triboelectric factor, \(S/k\) and ξ, in order
of decreasing \(S/k\). The values of \emph{S} are used for \(S_{K}\)
(Sec. IV B).

\begin{longtable}[]{@{}
  >{\raggedright\arraybackslash}p{(\columnwidth - 14\tabcolsep) * \real{0.1250}}
  >{\raggedright\arraybackslash}p{(\columnwidth - 14\tabcolsep) * \real{0.1250}}
  >{\raggedright\arraybackslash}p{(\columnwidth - 14\tabcolsep) * \real{0.1250}}
  >{\raggedright\arraybackslash}p{(\columnwidth - 14\tabcolsep) * \real{0.1250}}
  >{\raggedright\arraybackslash}p{(\columnwidth - 14\tabcolsep) * \real{0.1250}}
  >{\raggedright\arraybackslash}p{(\columnwidth - 14\tabcolsep) * \real{0.1250}}
  >{\raggedright\arraybackslash}p{(\columnwidth - 14\tabcolsep) * \real{0.1250}}
  >{\raggedright\arraybackslash}p{(\columnwidth - 14\tabcolsep) * \real{0.1250}}@{}}
\toprule\noalign{}
\begin{minipage}[b]{\linewidth}\raggedright
Material
\end{minipage} & \begin{minipage}[b]{\linewidth}\raggedright
\(\rho_{m}\) (g cm\textsuperscript{−3})
\end{minipage} & \begin{minipage}[b]{\linewidth}\raggedright
\emph{c} (J g\textsuperscript{−1} K\textsuperscript{−1})
\end{minipage} & \begin{minipage}[b]{\linewidth}\raggedright
\emph{k} (W m\textsuperscript{−1} K\textsuperscript{−1})
\end{minipage} & \begin{minipage}[b]{\linewidth}\raggedright
\emph{S} (µV K\textsuperscript{−1})
\end{minipage} & \begin{minipage}[b]{\linewidth}\raggedright
\(S/k\) (V m W\textsuperscript{−1})
\end{minipage} & \begin{minipage}[b]{\linewidth}\raggedright
ξ (10\textsuperscript{−6} V m\textsuperscript{2} s\textsuperscript{1/2} J\textsuperscript{−1})
\end{minipage} & \begin{minipage}[b]{\linewidth}\raggedright
\(\sqrt{\alpha}\) (10\textsuperscript{−4} m s\textsuperscript{−1/2})
\end{minipage} \\
\midrule\noalign{}
\endhead
\bottomrule\noalign{}
\endlastfoot
Wool & 0.026 & 1.37 & 0.034 & 6458 & 1.9×10\textsuperscript{−1} & 186 & 9.8 \\
PP & 0.90 & 1.68 & 0.22 & 13821 & 6.3×10\textsuperscript{−2} & 24.0 & 3.8 \\
Silk & 1.40 & 1.24 & 0.256 & 12201 & 4.8×10\textsuperscript{−2} & 18.3 & 3.8 \\
Nylon & 1.24 & 1.50 & 0.27 & 11118 & 4.1×10\textsuperscript{−2} & 15.7 & 3.8 \\
NR & 0.96 & 1.89 & 0.35 & 9392 & 2.7×10\textsuperscript{−2} & 11.8 & 4.4 \\
Cellulose & 1.60 & 1.40 & 5.7 & 12604 & 2.2×10\textsuperscript{−3} & 3.53 & 16 \\
Al & 2.70 & 0.95 & 238 & −2.5 & −1.1×10\textsuperscript{−8} & −0.0001 & 96 \\
Si & 2.33 & 0.70 & 130 & −1769 & −1.4×10\textsuperscript{−5} & −0.121 & 89 \\
Quartz & 2.5 & 0.78 & 1.4 & −13434 & −9.6×10\textsuperscript{−3} & −8.13 & 8.5 \\
Sulfur & 2.07 & 0.72 & 0.27 & −7492 & −2.8×10\textsuperscript{−2} & −11.8 & 4.3 \\
PE & 0.93 & 1.83 & 0.46 & −13846 & −3.0×10\textsuperscript{−2} & −15.6 & 5.2 \\
PTFE & 2.20 & 1.05 & 0.26 & −12291 & −4.7×10\textsuperscript{−2} & −15.9 & 3.4 \\
PDMS & 0.97 & 1.6 & 0.2 & −12568 & −6.3×10\textsuperscript{−2} & −22.6 & 3.6 \\
PVC & 1.38 & 0.96 & 0.15 & −12449 & −8.3×10\textsuperscript{−2} & −27.9 & 3.4 \\
\end{longtable}

\hypertarget{references}{%
\subsection{References}\label{references}}

{[}1{]} D. J. Lacks and T. Shinbrot, Long-standing and unresolved issues
in triboelectric charging, Nat. Rev.~Chem. \textbf{3}, 465 (2019).

{[}2{]} D. J. Lacks and R. M. Sankaran, Contact electrification of
insulating materials, J. Phys. D: Appl. Phys. \textbf{44}, 453001
(2011).

{[}3{]} E.-C. Shin, J.-H. Mun, S. Baek, J. Jung, and Y.-H. Kim, Recent
progress in understanding the microscopic origin of triboelectricity
from mechanochemistry to thermoelectricity, Chem. Phys. Rev.~\textbf{4},
031305 (2023).

{[}4{]} W. R. Harper, The Volta effect as a cause of static
electrification, Proc. R. Soc. Lond. A \textbf{205}, 83 (1951).

{[}5{]} J. C. Sobarzo, F. Pertl, D. M. Balazs, T. Costanzo, M. Sauer, A.
Foelske, M. Ostermann, C. M. Pichler, Y. Wang, Y. Nagata, M. Bonn, and
S. Waitukaitis, Spontaneous ordering of identical materials into a
triboelectric series, Nature \textbf{638}, 664 (2025).

{[}6{]} L. S. McCarty and G. M. Whitesides, Electrostatic charging due
to separation of ions at interfaces: Contact electrification of ionic
electrets, Angew. Chem. Int. Ed. \textbf{47}, 2188 (2008).

{[}7{]} H. T. Baytekin, A. Z. Patashinski, M. Branicki, B. Baytekin, S.
Soh, and B. A. Grzybowski, The mosaic of surface charge in contact
electrification, Science \textbf{333}, 308 (2011).

{[}8{]} K. P. Olson and L. D. Marks, A quantitative model of
triboelectric charge transfer, Friction \textbf{13}, 9440937 (2025).

{[}9{]} C. A. Mizzi, A. Y. W. Lin, and L. D. Marks, Does
flexoelectricity drive triboelectricity?, Phys. Rev.~Lett. \textbf{123},
116103 (2019).

{[}10{]} E.-C. Shin, J.-H. Ko, H.-K. Lyeo, and Y.-H. Kim, Derivation of
a governing rule in triboelectric charging and series from
thermoelectricity, Phys. Rev.~Res. \textbf{4}, 023131 (2022).

{[}11{]} J.-H. Mun, E.-C. Shin, J. Seo, and Y.-H. Kim, Triboelectric
charge transfer theory driven by thermoelectric effect, Phys. Rev.~Res.
\textbf{7}, L032067 (2025).

{[}12{]} H. Zou, Y. Zhang, L. Guo, P. Wang, X. He, G. Dai, H. Zheng, C.
Chen, A. C. Wang, C. Xu, and Z. L. Wang, Quantifying the triboelectric
series, Nat. Commun. \textbf{10}, 1427 (2019).

{[}13{]} J.-H. Mun, E.-C. Shin, J. Seo, and Y.-H. Kim, Erratum:
Triboelectric charge transfer theory driven by thermoelectric effect
{[}Phys. Rev.~Res. 7, L032067 (2025){]} (in preparation).

{[}14{]} P. E. Shaw and C. S. Jex, Tribo-electricity and friction. III.
Solid elements and textiles, Proc. R. Soc. Lond. A \textbf{118}, 108
(1928).

{[}15{]} S. R. Waitukaitis, V. Lee, J. M. Pierson, S. L. Forman, and H.
M. Jaeger, Size-dependent same-material tribocharging in insulating
grains, Phys. Rev.~Lett. \textbf{112}, 218001 (2014).

{[}16{]} M. R. Peterson and B. S. Shastry, Kelvin formula for
thermopower, Phys. Rev.~B \textbf{82}, 195105 (2010).

{[}17{]} D. G. Cahill, P. V. Braun, G. Chen, D. R. Clarke, S. Fan, K. E.
Goodson, P. Keblinski, W. P. King, G. D. Mahan, A. Majumdar, H. J.
Maris, S. R. Phillpot, E. Pop, and L. Shi, Nanoscale thermal transport.
II. 2003--2012, Appl. Phys. Rev.~\textbf{1}, 011305 (2014).

{[}18{]} H. S. Carslaw and J. C. Jaeger, \emph{Conduction of Heat in
Solids}, 2nd ed.~(Clarendon Press, Oxford, 1959).

{[}19{]} E. T. Swartz and R. O. Pohl, Thermal boundary resistance,
Rev.~Mod. Phys. \textbf{61}, 605 (1989).

{[}20{]} H. Blok, Theoretical study of temperature rise at surfaces of
actual contact under oiliness lubricating conditions, Proc. Inst. Mech.
Eng. (General Discussion on Lubrication) \textbf{2}, 222 (1937).

{[}21{]} J. F. Archard, The temperature of rubbing surfaces, Wear
\textbf{2}, 438 (1959).

{[}22{]} K. L. Johnson, \emph{Contact Mechanics} (Cambridge University
Press, Cambridge, 1985).

{[}23{]} N. W. Ashcroft and N. D. Mermin, \emph{Solid State Physics}
(Holt, Rinehart and Winston, New York, 1976).

{[}24{]} S. M. Sze and K. K. Ng, \emph{Physics of Semiconductor
Devices}, 3rd ed.~(Wiley, Hoboken, 2007).

{[}25{]} AGC Chemicals, Fluon PTFE (product brochure, 2024), p.~3.

{[}26{]} G. Binnig, H. Rohrer, Ch. Gerber, and E. Weibel, Tunneling
through a controllable vacuum gap, Appl. Phys. Lett. \textbf{40}, 178
(1982).

{[}27{]} J. Lowell and A. C. Rose-Innes, Contact electrification, Adv.
Phys. \textbf{29}, 947 (1980).

{[}28{]} C. R. Crowell and R. A. Armstrong, Temperature dependence of
the work function of silver, sodium, and potassium, Phys.
Rev.~\textbf{114}, 1500 (1959).

{[}29{]} H. Cho, H. Y. Yoon, J. H. Kim, and J. Y. Park, Molecular
factors governing triboelectric energy conversion: From surface
chemistry to dynamic charge transport, J. Phys. Chem. Lett. \textbf{17},
13113 (2026).

{[}30{]} S. Lin, L. Xu, C. Xu, X. Chen, A. C. Wang, B. Zhang, P. Lin, Y.
Yang, H. Zhao, and Z. L. Wang, Electron transfer in nanoscale contact
electrification: Effect of temperature in the metal--dielectric case,
Adv. Mater. \textbf{31}, 1808197 (2019).

{[}31{]} J. D. Jackson, \emph{Classical Electrodynamics}, 3rd
ed.~(Wiley, New York, 1999).

{[}32{]} E.-S. Lee, S. Cho, H.-K. Lyeo, and Y.-H. Kim, Seebeck effect at
the atomic scale, Phys. Rev.~Lett. \textbf{112}, 136601 (2014).

{[}33{]} S. Cho, S. D. Kang, W. Kim, E.-S. Lee, S.-J. Woo, K.-J. Kong,
I. Kim, H.-D. Kim, T. Zhang, J. A. Stroscio, Y.-H. Kim, and H.-K. Lyeo,
Thermoelectric imaging of structural disorder in epitaxial graphene,
Nat. Mater. \textbf{12}, 913 (2013).

{[}34{]} Z. Zhang, T. He, J. Zhao, G. Liu, Z. L. Wang, and C. Zhang,
Tribo-thermoelectric and tribovoltaic coupling effect at
metal--semiconductor interface, Mater. Today Phys. \textbf{16}, 100295
(2021).

{[}35{]} J. Liu, A. Goswami, K. Jiang, F. Khan, S. Kim, R. McGee, Z. Li,
Z. Hu, J. Lee, and T. Thundat, Direct-current triboelectricity
generation by a sliding Schottky nanocontact on MoS\textsubscript{2}
multilayers, Nat. Nanotechnol. \textbf{13}, 112 (2018).

{[}36{]} X. Xu, N. M. Gabor, J. S. Alden, A. M. van der Zande, and P. L.
McEuen, Photo-thermoelectric effect at a graphene interface junction,
Nano Lett. \textbf{10}, 562 (2010).

{[}37{]} N. M. Gabor, J. C. W. Song, Q. Ma, N. L. Nair, T.
Taychatanapat, K. Watanabe, T. Taniguchi, L. S. Levitov, and P.
Jarillo-Herrero, Hot carrier--assisted intrinsic photoresponse in
graphene, Science \textbf{334}, 648 (2011).

{[}38{]} G. Kleyman, T. Kang, J. Twiefel, and W. Voit, Characterization
of triboelectric charge generation between PTFE and nylon after repeated
contacts, Energy Harvest. Syst. \textbf{4}, 165 (2017).

{[}39{]} F. P. Bowden and D. Tabor, \emph{The Friction and Lubrication
of Solids} (Clarendon Press, Oxford, 1950).

{[}40{]} J. E. Mark (ed.), \emph{Physical Properties of Polymers
Handbook}, 2nd ed.~(Springer, New York, 2007).

{[}41{]} D. Kang, J.-H. Mun, S. Baek, J. Seo, S. Jungthawan, Y. W. Kim,
and Y.-H. Kim, Tribocharging of granular materials dictated by geometric
and thermoelectric effects, arXiv:2610.36757; revised version in
preparation.

{[}42{]} J. C. Sobarzo and S. Waitukaitis, Multiple charge carrier
species as a possible cause for triboelectric cycles, Phys. Rev.~E
\textbf{109}, L032108 (2024).

{[}43{]} P. S. H. Henry, The role of asymmetric rubbing in the
generation of static electricity, Br. J. Appl. Phys. \textbf{4}, S31
(1953).

{[}44{]} A. G. Kline, M. X. Lim, and H. M. Jaeger, Precision measurement
of tribocharging in acoustically levitated sub-millimeter grains,
Rev.~Sci. Instrum. \textbf{91}, 023908 (2020).

\end{document}